\documentclass[aps,prX,floatfix,10pt,twocolumn,superscriptaddress,nofootinbib]{revtex4-2}

\usepackage[T1]{fontenc}
\usepackage[utf8]{inputenc}
\usepackage[english]{babel}
\usepackage{CJKutf8} %
\DeclareUnicodeCharacter{FF0C}{,}
\usepackage{microtype}
\usepackage{nicefrac}
\usepackage{soul}        %
\setstcolor{red}
\setul{}{1.5pt}
\usepackage[dvipsnames]{xcolor}
\usepackage{color}
\usepackage{contour}
\newcommand{\specialstar}{{\footnotesize\contour{Red}{$\color{Goldenrod}\bigstar$}}}

\usepackage{amsmath}
\usepackage{amsfonts}
\usepackage{amssymb}
\usepackage{amstext}
\usepackage{amsthm}
\usepackage{amsbsy}
\usepackage{mathtools}
\usepackage{mathdots}
\usepackage{bm}
\usepackage{dsfont}
\usepackage{braket}
\usepackage{graphicx}
\usepackage{float}
\usepackage{array}
\usepackage{multirow}
\usepackage{makecell}
\usepackage{booktabs}
\newcolumntype{C}{>{$}c<{$}}
\AtBeginDocument{
\heavyrulewidth=.08em
\lightrulewidth=.05em
\cmidrulewidth=.03em
\belowrulesep=.65ex
\belowbottomsep=0pt
\aboverulesep=.4ex
\abovetopsep=0pt
\cmidrulesep=\doublerulesep
\cmidrulekern=.5em
\defaultaddspace=.5em
\tabcolsep=7pt
}
\definecolor{emerald}{rgb}{0.07, 0.53, 0.03}

\usepackage[colorlinks=true,
            citecolor=blue,
            urlcolor=cyan]{hyperref}

\usepackage{nameref}
\usepackage{verbatim}
\makeatletter
\let\latex@addcontentsline\addcontentsline
\renewcommand{\addcontentsline}[3]{}
\makeatother

\begin{document}

\title{Symmetry protection and nonreciprocity in qubit dimers with strong spatiotemporal modulation}

\author{Zhiyin Tu}
\affiliation{Department of Electrical and Computer Engineering, University of Maryland, College Park, Maryland 20742, USA}
\affiliation{Joint Quantum Institute, University of Maryland, College Park, Maryland 20742, USA}

\author{Bo-Syun Pan}
\affiliation{Joint Quantum Institute, University of Maryland, College Park, Maryland 20742, USA}
\affiliation{Department of Physics and Center for Theoretical Physics, National Taiwan University, Taipei 106319, Taiwan}

\author{\begin{CJK}{UTF8}{gbsn}Yu-Xin Wang (王语馨)\end{CJK}}
\affiliation{Joint Center for Quantum Information and Computer Science, NIST/University of Maryland, College Park, Maryland 20742, USA}

\author{Ali Fahimniya}
\affiliation{Joint Quantum Institute, University of Maryland, College Park, Maryland 20742, USA}
\affiliation{Joint Center for Quantum Information and Computer Science, NIST/University of Maryland, College Park, Maryland 20742, USA}

\author{Gaurav Bahl}
\affiliation{Department of Mechanical Science and Engineering, University of Illinois at Urbana-Champaign, Urbana, Illinois 61801, USA}
\affiliation{Illinois Quantum Information Science and Technology Center, University of Illinois at Urbana-Champaign, Urbana, Illinois 61801, USA}

\author{Chiao-Hsuan Wang}
\affiliation{Department of Physics and Center for Theoretical Physics, National Taiwan University, Taipei 106319, Taiwan}
\affiliation{Center for Quantum Science and Engineering, National Taiwan University, Taipei 106319, Taiwan}
\affiliation{Physics Division, National Center for Theoretical Sciences, Taipei 106319, Taiwan}

\author{Alexey V. Gorshkov}
\affiliation{Joint Quantum Institute, University of Maryland, College Park, Maryland 20742, USA}
\affiliation{Joint Center for Quantum Information and Computer Science, NIST/University of Maryland, College Park, Maryland 20742, USA}

\author{Alicia J.  Koll\'ar}
\affiliation{Joint Quantum Institute, University of Maryland, College Park, Maryland 20742, USA}
\affiliation{Department of Physics, University of Maryland, College Park, Maryland 20742, USA}
\affiliation{Maryland Quantum Materials Center, Department of Physics, University of Maryland, College Park, Maryland 20742, USA}

\begin{abstract}
Spatiotemporally modulated (SPTM) chains and dimers of harmonic oscillators are known to generate nonreciprocity and effective non-Hermitian physics on chip without the use of magnets, and have been used to implement directional on-chip signal processing both for classical photonics and quantum microwave circuits.
Here we use superconducting circuits to experimentally realize an SPTM dimer featuring coupled modulated qubits in the low-loss Hamiltonian limit and demonstrate the existence of a simple analytic description for SPTM dimers at arbitrary modulation strength and phase with a macroscopic number of symmetry-protected exact level crossings. 
We show that, unlike linear response in SPTM harmonic-oscillator dimers, which can exhibit large nonreciprocity off resonance, 
nonreciprocity in qubit-like observables occurs only near resonance with a symmetry-protected crossing of the Hamiltonian.

\end{abstract}

\maketitle

\section{Introduction}\label{sec:intro}

Spatiotemporally modulated (SPTM) chains and dimers, in which degenerate spatial sites are subjected to phased frequency modulation on each site, 
have attracted considerable attention due to their ability to generate nonreciprocity and effective non-Hermitian physics~\cite{estep2014magnetic,sounas2017np,torunbalci2018fbar,yu2018magnetic,peterson2019strong,nagulu2020ne,kim2021chip,Murch2024superconducting,Orsel2025,pure_gyration}, including exceptional points with giant isolation~\cite{peterson2019strong,Orsel2025} and gyration points with a nonreciprocal $\pi$ phase shift in transmission~\cite{Orsel2025,pure_gyration}.
The SPTM architecture is highly versatile and has been realized in a variety of hardware modalities and frequency bands, some compatible with classical on-chip signal processing~\cite{torunbalci2018fbar,yu2018magnetic,peterson2019strong,kim2021chip,Orsel2025} and others with the quantum microwave domain of superconducting circuits~\cite{Murch2024superconducting,pure_gyration}.

The systems are generally described in a Floquet extended-zone picture~\cite{Sambe1973,Shirley1965} in which the modulation-induced sidebands constitute a synthetic dimension, and differences in modulation phase across spatial sites produce effective magnetic fields in the combined space of the chain axis and the synthetic dimension~\cite{photonic_gauge_shanhui_2012,photonic_gauge_experimental_shanhui_2013,Shanhui2016,dutt2020single,peterson2019strong,Orsel2025,kim2021chip,pure_gyration}.
The interplay between this synthetic Aharonov--Bohm effect and loss, including input-output coupling, leads to nonreciprocal transport through the SPTM chain.
The strongest nonreciprocity arises in a regime where the static coupling between sites, the modulation frequency, and the modulation depth are all comparable~\cite{peterson2019strong,Murch2024superconducting,Orsel2025,pure_gyration}, making general descriptions other than full brute-force numerics extremely challenging. 
Effective analytic models have been derived for SPTM harmonic oscillator dimers~\cite{peterson2019strong,Orsel2025}, but they rely on weak-modulation approximations and have not been generalized to SPTM in more general nonlinear lattice sites, e.g., SPTM qubit arrays.

Here, we use two coupled transmons~\cite{Koch2007,blais2021circuit} to realize the first SPTM qubit dimer, operating in the low-loss Hamiltonian limit.
We use qubit spectroscopy measurements to show that, despite strong modulation and competing energy scales, SPTM dimers exhibit a simple level structure with clean selection rules and a macroscopic density of symmetry-protected exact level crossings that can be described almost completely analytically. 
Furthermore, we construct a universal framework applicable to both linear (harmonic-oscillator) sites and nonlinear (qubit) sites, relating nonreciprocal transport to the SPTM dimer Hamiltonian.
The resulting driven-dissipative description reveals that nonreciprocity in SPTM qubit dimers is qualitatively different from that of the SPTM harmonic-oscillator dimers studied previously~\cite{Orsel2025,pure_gyration}, even though the synthetic-dimension (Floquet) normal-mode problem describing the harmonic-oscillator case and the single-excitation manifold of the coupled-qubit problem have the same structure.
Unlike the linear response in SPTM harmonic-oscillator dimers, which shows exceptional points and gyration points off resonance, total power and qubit population display nonreciprocity only near resonance with a symmetry-protected crossing of the Hamiltonian.

\subsection{Hamiltonian Phenomenology}

\begin{figure*}[t]
\centering
    \includegraphics[width=1\textwidth]{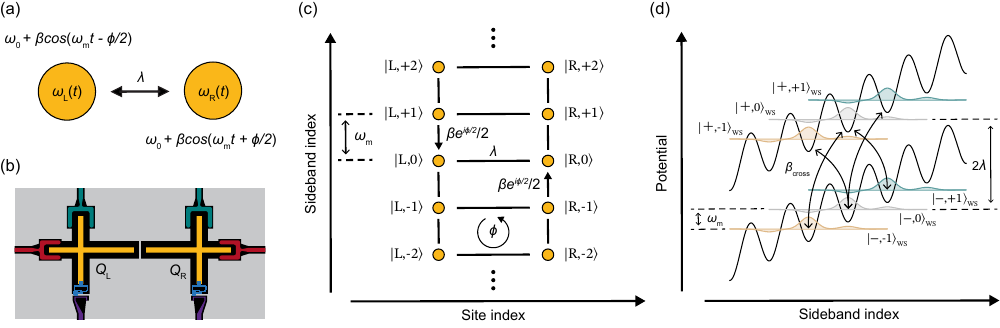}
    \vspace{-0.2cm}
	\caption{\label{WS_schematic}
            Degenerate modulated states as synthetic coupled Wannier--Stark (WS) ladders. (a) Schematic of two degenerate degrees of freedom (at $\omega_0$) with static coupling $\lambda$ under spatiotemporal modulation. $\beta$, $\omega_\text{m}$, and $\phi$ denote the modulation strength, modulation frequency, and differential modulation phase, respectively. (b) Device implementation (computer-aided design) using two capacitively coupled frequency-tunable transmons (yellow) with individual qubit drive (red), flux modulation (purple), and dispersive readout (green). (c) In the extended Floquet zone picture, modulation generates a synthetic dimension indexed by sideband number $n$ ($n \in \mathbb{Z}$), where the single-excitation manifold of each physical qubit maps onto a ladder of sideband states $\ket{L, n}$ and $\ket{R, n}$. Modulation induces nearest-neighbor hopping along each ladder, while the differential modulation phase $\phi$ imprints direction-dependent phase on the couplings, equivalent to a synthetic gauge field. The static coupling $\lambda$ hybridizes the sideband states from different sites. 
            (d) Transforming to a WS basis of the spatial-symmetry states $\ket{\pm}$ provides the most intuitive framework for understanding the coupled Floquet eigenspectrum of the modulated degenerate system,
            recasting the system as two non-degenerate coupled WS ladders in tilted synthetic potentials. Shaded curves indicate localized wave functions along the synthetic dimension. 
            Curved arrows indicate the allowed couplings between the wave functions shown.
            }  
\end{figure*}

We show that the SPTM dimer Hamiltonian is naturally described in terms of Wannier--Stark (WS) ladders~\cite{WS_solution} (Fig.~\ref{WS_schematic}(d)), whose individual lattice sites are symmetric and antisymmetric eigenstates of the static spatial coupling, rather than individual physical spatial sites. 
Within each spatial symmetry sector, the WS ladders have exact analytical solutions for arbitrary modulation strength and phase. The coupling between WS ladders of different spatial symmetry has simple selection rules protected by a combined space-time symmetry, leading to two fully decoupled sectors of Hilbert space and a macroscopic number of exact level crossings.
These protected level crossings are the origin of nonreciprocal transmission, i.e., the exceptional points and gyration points previously studied in SPTM dimers and chains~\cite{peterson2019strong,Orsel2025,pure_gyration}.

Furthermore, the nonzero couplings between the spatially-symmetric and spatially-antisymmetric WS ladders admit a simple $2\times2$ block-diagonal approximation, consisting only of pairs of coupled levels.
Level repulsion between these pairs can be treated exactly and leads to renormalization of the locations of the protected crossings. 
The exceptional points and gyration points previously observed in SPTM harmonic-oscillator dimers~\cite{Orsel2025,pure_gyration} rely on a protected crossing between the first-order sidebands, which occurs when both sidebands cross the center frequency.
In the absence of inter-ladder coupling, this crossing occurs when the modulation frequency is one half the static-coupling-induced energy splitting between the symmetric and antisymmetric normal modes. 
However, previous experiments observed pronounced blueshifts of the exceptional and gyration points~\cite{Orsel2025,pure_gyration}. 
The WS model presented here reveals that these shifts arise from level repulsion due to an avoided crossing (between the carrier and first-order sidebands), which is resonant only at \emph{twice} the modulation frequency.

We validate the simple picture described above using a pair of coupled superconducting transmon qubits~\cite{Koch2007,blais2021circuit} (Fig.~\ref{WS_schematic}(b)).
The high quality factors available in the hardware platform, along with the large modulation depths made possible by SQUID modulators~\cite{quantumengineering}, enable ready access to the level spectrum of the Floquet Hamiltonian over a broad range of modulation strengths, up to and including modulation depths much larger than the static coupling or modulation frequency.
The resulting device is equivalent to a dual-rail qubit architecture~\cite{SchoelkopfPNAS,PhysRevX.13.041022,dual_rail} in which \emph{both} qubits are flux modulated. In this picture, the spatially-symmetric and spatially-antisymmetric WS ladders described above constitute the two dual-rail states, and the inter-ladder couplings mediate dual-rail single-qubit gates, such that the type of gate is determined by the phase \emph{difference} between the frequency modulation occurring on each physical qubit site.

\subsection{Nonreciprocal Transport}
We also extend the SPTM Hamiltonian description above to include the effects of internal loss and input-output coupling and provide a general picture of nonreciprocal transport through SPTM dimers, for both harmonic-oscillator and qubit sites. 
We consider the general scenario of an SPTM dimer that is probed on one site using a coherent drive tone and examine the response of different measurement observables on the other site.
Using coupled-mode theory and a Floquet--Lindblad formalism, we show how nonreciprocal transport configurations emerge from the Hamiltonian structure and selection rules of the underlying static system. 
We find that the strength of the observed nonreciprocity depends strongly on the particular measurement observable. 

In particular, nonreciprocity in qubit population or total oscillator power requires markedly different modulation configurations from the nonreciprocity typically studied in the context of nonreciprocal transport of coherent signals in harmonic-oscillator SPTM chains. The latter is generally described in terms of an effective non-Hermitian Hatano--Nelson (HN) model~\cite{HN1996,HN1998,Orsel2025,pure_gyration} with effective forward and reverse couplings that describe transmission of the carrier field. 
Exceptional points, where one coupling coefficient vanishes, and gyration points, where the coefficients have opposite sign, directly manifest in unidirectional transport or a nonreciprocal $\pi$ phase shift of the carrier field.
However, the HN couplings are not sufficient to describe nonreciprocity of general variables. 
Instead, we formulate a general Green's function description of the SPTM dimer, which incorporates the standard carrier-field HN model as a special case.
The total oscillator power and qubit population are described by higher powers of the Green's function and include direct contributions from all sidebands, while nonreciprocity in these quantities differs strongly from the carrier-field case.
Unlike the carrier field, which shows exceptional points and gyration points off resonance, total power and qubit population display nonreciprocity only when Hamiltonian eigenenergies are near the probe frequency, and full extinction is generally not possible.

\subsection{Organization}
The remainder of the manuscript is organized as follows. 
In Sec.~\ref{sec:model}, we introduce the full SPTM dimer Hamiltonian under consideration, along with its synthetic-dimension description. 
In Sec.~\ref{sec:WSandSelectionRules}, we demonstrate the effective description in terms of WS ladders acting on the spatially-symmetric and spatially-antisymmetric combinations of the two dimer sites, as well as the selection-rule structure governing the coupling between the two WS ladders. We show that the selection rules lead to two decoupled sectors of Hilbert space and a macroscopic number of symmetry-protected crossings between WS eigenstates. 
In Sec.~\ref{sec:nonreciprocity}, we include the effects of loss and input-output coupling and show the connection between the SPTM Hamiltonian and nonreciprocity in different measurement observables.
The general Green's function picture of the SPTM harmonic-oscillator dimer and the Floquet--Lindblad formalism for the SPTM qubit dimer are given in Appendices~\ref{app:FloquetFormalism}--\ref{app:QubitFloquetLindblad}. 
Extended simulations of nonreciprocity versus loss rate and measurement observable are shown in Appendix~\ref{app:extendedSims}, and experimental details are described in Appendices~\ref{sec:device_characterization}--\ref{sec:modulation_calibration}.

\begin{figure*}[t]
\centering
    \includegraphics[width=1\textwidth]{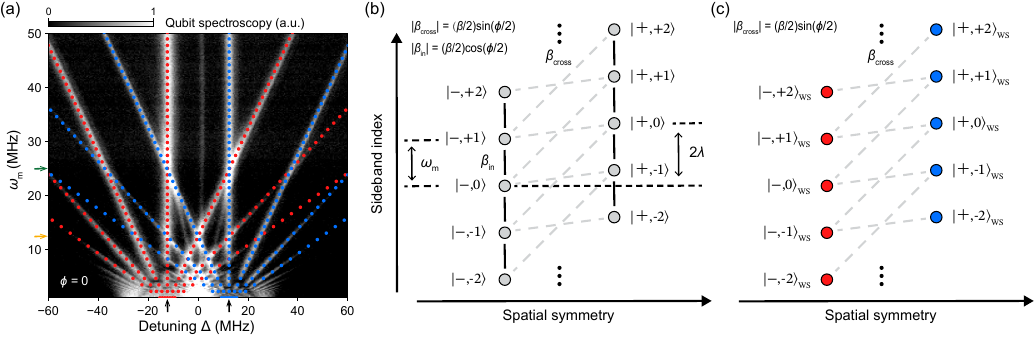}
    \vspace{-0.2cm}
	\caption{\label{phi=0}
            Effective WS description. (a) Qubit spectroscopy at $\phi=0$ with $\beta=15$~MHz. Blue and red dotted overlays indicate $\Delta=\lambda+n\omega_\text{m}$ and $\Delta=-\lambda+n\omega_\text{m}$, respectively, for $|n|\leq3$. Additional weak spectral lines originate from higher-order two-photon processes and are beyond the single-excitation manifold (similarly for the spectroscopy data in Figs.~\ref{phi=90_180} and \ref{strong_beta}). The two black arrows on the x-axis mark $\Delta=\pm\lambda$, while the yellow and green arrows on the y-axis mark $\omega_\text{m}=\lambda$ and $2\lambda$, respectively (similarly for the spectroscopy data in Figs.~\ref{phi=90_180} and \ref{strong_beta}). (b) Energy level and coupling diagram in the eigenbasis of static coupling $\lambda$. $\ket{\pm,n}$ denote the symmetric and antisymmetric modes, respectively. The intra-ladder coupling $\beta_\text{in}$ and inter-ladder coupling $\beta_\text{cross}$ emerge due to the basis transformation. Each ladder is equivalent to a particle in a periodic potential subject to a constant electric field along the chain, with $\beta_{\rm in}$ providing the hopping and the evenly spaced energies forming the tilted potential of a WS ladder. At $\phi=0$, the inter-ladder coupling vanishes (dashed lines) while the intra-ladder coupling remains finite. (c) Equivalent representation in the WS basis. In this basis ($\ket{+,n}_\text{WS}$ in blue and $\ket{-,n}_\text{WS}$ in red), the only remaining coupling term is $\beta_\text{cross}$ due to the translated structure of the WS eigenstates. $\beta_\text{cross}$ vanishes at $\phi=0$ (dashed lines), therefore, the two WS ladders are completely decoupled as shown in (a).
            }  
\end{figure*}

\section{The Model}\label{sec:model}

We consider a general system of two degenerate states with static coupling $\lambda$, whose on-site energies are subject to spatiotemporal modulation, as illustrated in Fig.~\ref{WS_schematic}(a). The modulation takes the form of $\omega_{\mathrm{L}}(t)=\omega_0+\beta\cos{(\omega_\text{m}t-\phi/2)}$ and $\omega_{\mathrm{R}}(t)=\omega_0+\beta\cos{(\omega_\text{m}t+\phi/2)}$, where $\beta$, $\omega_{\rm m}$, and $\phi$ denote the modulation strength, frequency, and differential phase, respectively. As shown in Fig.~\ref{WS_schematic}(b), our experimental implementation consists of two capacitively coupled frequency-tunable transmons~\cite{Koch2007, Martinis2013,Martinis2014}, whose transition frequencies are modulated in situ by applying ac flux bias through on-chip flux bias lines, generating oscillating magnetic flux through the asymmetric dc superconducting quantum interference device (SQUID) of each qubit. The system Hamiltonian is
\begin{align}
\hat{H}(t) ={}&
\hbar\sum_{j=\mathrm{L},\mathrm{R}}
\left[\omega_0+\beta\cos(\omega_\mathrm{m} t+\phi_j)\right]
\hat{\sigma}_{j,+}\hat{\sigma}_{j,-} \nonumber \\
&+ \hbar\lambda\left(\hat{\sigma}_{\mathrm{L},+}\hat{\sigma}_{\mathrm{R},-}+\hat{\sigma}_{\mathrm{L},-}\hat{\sigma}_{\mathrm{R},+}\right),
\label{time_dependent_Hamiltonian}
\end{align}
where the transmons are dc-biased near $\omega_0/2\pi=4.5$~GHz in our experiments, and we set $\phi_{\mathrm{L}} = -\phi/2$, $\phi_{\mathrm{R}} = \phi/2$ for simplicity. Factors of $2 \pi$ in angular frequencies are suppressed in the remainder of the manuscript, and we set $\hbar=1$ hereafter.

Because Eq.~\eqref{time_dependent_Hamiltonian} is periodic in time with period $2\pi/\omega_\text{m}$, Floquet theory allows the dynamics to be recast in an extended Floquet zone or synthetic-dimension picture~\cite{Shirley1965,Sambe1973,Shanhui2016,peterson2019strong} (see Appendix~\ref{app:FloquetFormalism} for details). Since the cosine modulation term contains both $e^{+i(\omega_{\rm m} t+\phi_j)}$ and $e^{-i(\omega_{\rm m} t+\phi_j)}$ components, the oscillatory terms couple Fourier components whose sideband indices differ by $\pm 1$. We therefore introduce the sideband basis for the single-excitation manifold
$\ket{j,n}=\ket{j}\otimes\ket{n}$, where $j=\rm L,R$ labels the physical qubit and $n\in\mathbb{Z}$ is the sideband index. In this representation, the static coupling $\lambda$ hybridizes $\ket{L,n}$ and $\ket{R,n}$ at fixed sideband index, while the modulation induces nearest-neighbor hopping between $\ket{j,n}$ and $\ket{j,n\pm1}$. Each sideband is offset in energy by $n\omega_\text{m}$, generating the tilted synthetic dimension illustrated in Fig.~\ref{WS_schematic}(c).

This extended-Floquet-zone representation provides the most direct synthetic-lattice interpretation of the modulated system within the single-excitation manifold. The differential modulation phase $\phi$ enters as a direction-dependent phase on the synthetic hopping terms, equivalent to a gauge field that threads an effective flux through each plaquette~\cite{photonic_gauge_shanhui_2012,photonic_gauge_experimental_shanhui_2013,Shanhui2016,fang2017generalized,dutt2020single,roushan2017,rosen2024,peterson2019strong,Orsel2025,kim2021chip,pure_gyration}. This mapping provides a transparent connection between the modulated Hamiltonian and an effective lattice model. However, because the degenerate qubits are strongly hybridized by the static coupling, the resulting Floquet eigenspectrum is more naturally understood in a different basis.

Transforming to the hybridized eigenbasis of the static coupling leads to an intuitive and quantitatively predictive description of the Floquet eigenspectrum in terms of two coupled WS ladders. A WS ladder arises when a particle in a periodic lattice is subjected to a constant electric field, producing a set of evenly spaced localized eigenstates. In our system, the synthetic dimension formed by the Floquet sidebands naturally acquires such a tilted potential through the sideband energy spacing $n\omega_\text{m}$, while the hybridized symmetric and antisymmetric eigenmodes define two parallel ladders. As shown in Fig.~\ref{WS_schematic}(d), this representation reduces the complex Floquet problem to a simple coupling picture with clear selection rules governing interactions between states on the two WS ladders. This picture makes it straightforward to visualize how the Floquet eigenmodes interact, which crossings remain protected or develop avoided crossings, and how the rich spectroscopic structure emerges from the interplay between inter-ladder coupling and the underlying symmetry of the system.

\section{Wannier--Stark Description and Selection Rules}\label{sec:WSandSelectionRules}

In this section, we show that the Floquet eigenspectrum of the modulated coupled-qubit system can be understood in terms of two coupled WS ladders with simple selection rules. We focus on the single-excitation manifold, within which this framework applies equally to coupled qubits and coupled simple harmonic oscillators. Differences between the two systems become important primarily in their driven-dissipative and nonreciprocal transmission response, which will be discussed in Sec.~\ref{sec:nonreciprocity}.

\begin{figure*}[t]
\centering
    \includegraphics[width=1\textwidth]{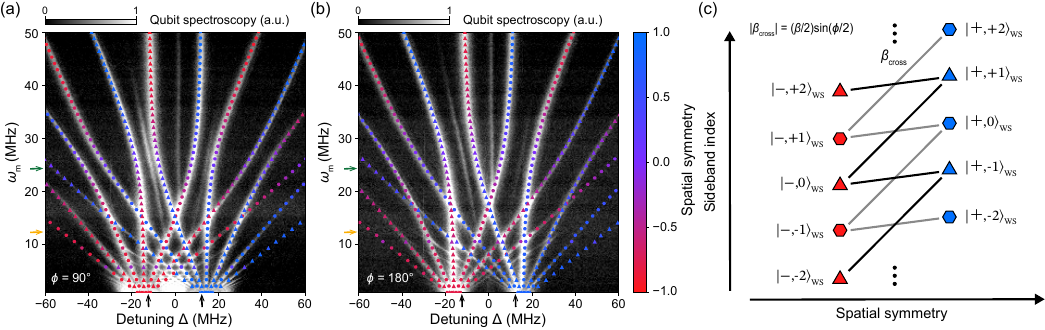}
    \vspace{-0.2cm}
	\caption{\label{phi=90_180}
            Coupled WS ladders and symmetry-protected crossings. (a,b) Qubit spectroscopy at $\phi=90^\circ$ ($|\beta_\text{in}|,~|\beta_\text{cross}|\neq0$) and $\phi=180^\circ$ ($|\beta_\text{in}|=0,~|\beta_\text{cross}|$ maximized), respectively, with $\beta=15$~MHz. Theory overlays (for $|n|\leq3$) are colored by the spatial symmetry of the corresponding states (blue for $\ket{+,n}_\text{WS}$ and red for $\ket{-,n}_\text{WS}$), while marker shape identifies the two decoupled sectors in Hilbert space illustrated in (c). Nonzero $\phi$ activates coupling between the two WS ladders, giving rise to two decoupled sectors in Hilbert space protected by a generalized parity symmetry, where avoided crossings only exist between states within the same sector (same marker shape). (c) Energy level and coupling diagram of two coupled WS ladders at $\phi\neq0$. 
            }  
\end{figure*}

\begin{figure}[h]
\centering
    \includegraphics[width=1\columnwidth]{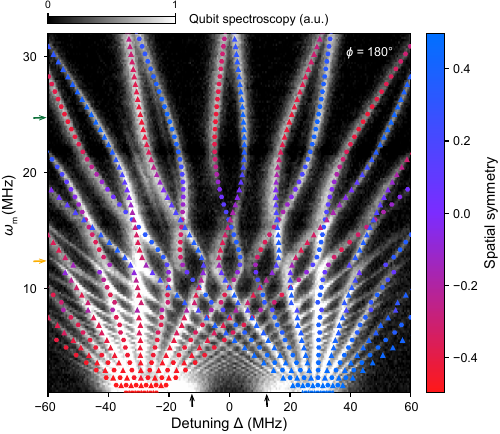}
    \vspace{-0.2cm}
	\caption{\label{strong_beta}
            Strong-modulation regime. Qubit spectroscopy at $\phi=180^\circ$ with $\beta=40$~MHz. As the modulation strength increases, higher-order coupling processes become prominent, leading to additional avoided crossings beyond the lowest-order features shown previously. Nonetheless, symmetry-protected crossings remain robust.
            }  
\end{figure}

We probe this eigenspectrum experimentally using qubit spectroscopy, in which a weak microwave probe is applied while its frequency $\omega_{\rm p}$ is swept. Resonant excitation occurs when the probe frequency matches an allowed transition from the ground state into a Floquet eigenstate. 
Qubit spectroscopy data (Figs.~\ref{phi=0}--\ref{strong_beta}) are therefore shown as a function of the probe detuning $\Delta = \omega_{\rm p}-\omega_0$, where $\omega_0$ is the bare qubit frequency.

As shown in Fig.~\ref{phi=0}(a), at $\phi=0$,
two fans of spectral lines with lateral spacing $\omega_{\rm m}$ appear.
These transitions emerge from the eigenfrequencies $\Delta=\pm\lambda$ of the statically coupled qubits and correspond to the eigenenergies of the single-excitation manifold (red, blue overlays).
Additional weak spectral features outside the theory overlays arise from higher-order two-photon transitions involving the $\ket{00}\leftrightarrow\ket{11}$ manifold and are not captured by the single-excitation model considered here. The two dominant spectral fans naturally motivate transforming to the eigenbasis of the static coupling $\lambda$, consisting of the symmetric and antisymmetric modes
\begin{equation}
    \ket{\pm,n}=\ket{\pm}\otimes\ket{n} = \frac{\ket{L,n}\pm\ket{R,n}}{\sqrt{2}}.
\end{equation}
In this basis, the modulation naturally separates into two distinct processes: intra-ladder hopping within the same symmetry sector and inter-ladder hopping between opposite symmetry sectors, as
\begin{equation}
\begin{aligned}
\hat{\mathcal{H}}_{\rm in}\ket{\pm,n}
&= (\omega_0 \pm \lambda + n\omega_{\rm m}) \ket{\pm, n} \\
&\quad + \beta_{\rm in}\ket{\pm,n+1}
+\beta_{\rm in}^*\ket{\pm,n-1}, \\
\beta_{\rm in} &= \frac{\beta}{2}\cos\left(\frac{\phi}{2}\right),
\end{aligned}
\label{beta_in}
\end{equation}
and
\begin{equation}
\begin{aligned}
\hat{\mathcal{H}}_{\rm cross}\ket{\pm,n}
&= \beta_{\rm cross}\ket{\mp,n+1}
+\beta_{\rm cross}^*\ket{\mp,n-1}, \\
\beta_{\rm cross} &= -i\frac{\beta}{2}\sin\left(\frac{\phi}{2}\right),
\end{aligned}
\label{beta_cross}
\end{equation}
where $\hat{\mathcal{H}}=\hat{\mathcal{H}}_\mathrm{in}+\hat{\mathcal{H}}_\mathrm{cross}$ is the single-excitation block
of the Floquet Hamiltonian (see Appendix~\ref{app:FloquetFormalism} for details). Here, $\beta_{\rm in}$ couples neighboring sidebands within the same symmetry sector, while $\beta_{\rm cross}$ couples neighboring sidebands between opposite symmetry sectors.

Within each symmetry sector and neglecting $\beta_{\rm cross}$, the system reduces to a one-dimensional tight-binding lattice in a uniform energy gradient, which is precisely the canonical WS problem. The evenly spaced sideband energies provide the effective tilted potential, while $\beta_{\rm in}$ acts as nearest-neighbor hopping along the synthetic dimension. This single-ladder Hamiltonian has the exact eigenstates
\begin{equation}
    \ket{\pm,n}_{\rm WS}
    =
    \sum_{\ell}
    J_{n-\ell}
    \left(
    \frac{2\beta_{\rm in}}{\omega_\text{m}}
    \right)
    \ket{\pm,\ell},
\label{WS_eigenstate}
\end{equation}
which are localized superpositions of the $\ket{\pm,n}$ sideband states, with eigenenergies
$\omega_0\pm\lambda+n\omega_\text{m}$. Here, $J_n(x)$ denotes the $n$th Bessel function of the first kind. The coefficient of each sideband state depends only on its displacement $n-\ell$ from the center of the WS state.

Consequently, adjacent WS states are identical up to a discrete translation along the synthetic dimension, i.e.,
\begin{equation}
\begin{aligned}
    \hat{T}\ket{\pm,n}_{\rm WS}
    &=\sum_{\ell}
    J_{n-\ell}
    \left(
    \frac{2\beta_{\rm in}}{\omega_\text{m}}\right)\ket{\pm,\ell+1}
    \\
    &=\sum_{\ell'}
    J_{n-(\ell'-1)}
    \left(
    \frac{2\beta_{\rm in}}{\omega_\text{m}}\right)\ket{\pm,\ell'}
    \\
    &=\sum_{\ell'}
    J_{(n+1)-\ell'}
    \left(
    \frac{2\beta_{\rm in}}{\omega_\text{m}}\right)\ket{\pm,\ell'}
    \\
    &=\ket{\pm,n+1}_{\rm WS},
\end{aligned}
\end{equation}
where the translation operator acts on the $\ket{\pm,n}$ sideband basis as $
\hat{T}\ket{\pm,\ell}=\ket{\pm,\ell+1}$.

Transforming into the WS basis diagonalizes the intra-ladder Hamiltonian, so that $\ket{\pm,n}_{\rm WS}$ are the eigenstates of the two individual ladders. It remains now to show how the inter-ladder term $\hat{\mathcal{H}}_{\rm cross}$ acts in this new basis. Naively, since each WS eigenstate is a superposition of many bare sideband states, one might expect $\hat{\mathcal{H}}_{\rm cross}$ to generate additional long-range couplings beyond the original nearest-neighbor process $\beta_{\rm cross}$. However, the translation-invariant structure of the WS eigenstates causes these extra overlap contributions to cancel. Using Eqs.~\eqref{beta_cross} and \eqref{WS_eigenstate}, we have
\begin{widetext}
\begin{equation}
\begin{aligned}
\hat{\mathcal{H}}_{\rm cross}\ket{\pm,n}_{\rm WS}
&=
\sum_{\ell}
    J_{n-\ell}
    \left(
    \frac{2\beta_{\rm in}}{\omega_\text{m}}\right)\hat{\mathcal{H}}_{\rm cross}\ket{\pm,\ell}
\\
&=\sum_{\ell}
J_{n-\ell}
\left(\frac{2\beta_{\rm in}}{\omega_\text{m}}\right)
\Bigl(
\beta_{\rm cross}\ket{\mp,\ell+1}
+\beta_{\rm cross}^*\ket{\mp,\ell-1}
\Bigr)
\\
&=\beta_{\rm cross}\ket{\mp,n+1}_{\rm WS}+\beta^*_{\rm cross}\ket{\mp,n-1}_{\rm WS}.
\end{aligned}
\end{equation}
\end{widetext}
Thus, the WS transformation does not introduce additional coupling terms: $\hat{\mathcal{H}}_{\rm cross}$ retains the same nearest-neighbor selection rule between the two WS ladders, as illustrated in Figs.~\ref{phi=0}(c) and \ref{phi=90_180}(c). 
At $\phi=0$, $\beta_{\rm cross}=0$, causing the two WS ladders to become completely decoupled. This directly explains the independent spectral fans observed in Fig.~\ref{phi=0}(a), each corresponding to one uncoupled WS ladder.

At finite modulation phase, $\beta_{\rm cross}$ becomes nonzero, coupling the previously independent WS ladders. Because this inter-ladder interaction obeys the selection rules established above, only specific pairs of WS states hybridize. In particular, the selection rules give rise to the two decoupled sectors in Hilbert space illustrated in Fig.~\ref{phi=90_180}(c). Consequently, not all spectral crossings behave equivalently: crossings between states within the same sector develop avoided crossings, whereas crossings between decoupled sectors remain protected.

The origin of this protection is a conserved $\mathbb{Z}_2$ symmetry of the full time-dependent Hamiltonian $\hat{H}(t)$ (Eq.~\eqref{time_dependent_Hamiltonian}), related to exchange of the two qubits and time translation by half a modulation period.
This symmetry is most simply observed by considering the Hamiltonian 
\begin{equation}
\hat H'(t)=\hat H(t)-\bar{\omega}_{\mathrm{cm}}(t)\hat N,
\end{equation} 
where \(\bar{\omega}_{\mathrm{cm}}(t)=\frac{\beta}{2}\sum_{j=\mathrm{L},\mathrm{R}}\cos(\omega_\mathrm{m} t+\phi_j)\) denotes the site-averaged common-mode modulation and $\hat N=\sum_{j=\mathrm{L},\mathrm{R}}\hat\sigma_{j,+}\hat\sigma_{j,-}$ is the total excitation number.
$\hat{H}'(t)$ is invariant under the combination of qubit exchange and half-period time translation, i.e.,
\begin{equation}
\hat S\hat H'(t+\pi/\omega_\mathrm{m})\hat S^\dagger=\hat H'(t),
\end{equation}
where $\hat{S}$ denotes qubit exchange.
$\hat{H}(t)$ is not strictly invariant under the same operation; however, since $\hat{N}$ is conserved and $\omega_{\mathrm{cm}}(t)$ averages to zero over one modulation period, the subtracted term in $\hat{H}'(t)$ changes states within each excitation sector only by a periodic overall phase. Thus, up to excitation-number-dependent overall phases, the conserved $\mathbb{Z}_2$ symmetry of $\hat{H}'(t)$ also applies to $\hat{H}(t)$.

For the single-excitation-manifold extended-zone Hamiltonian $\hat{\mathcal{H}}=\hat{\mathcal{H}}_\mathrm{in}+\hat{\mathcal{H}}_\mathrm{cross}$, the corresponding symmetry operator is
\begin{align}
    \hat{\tau}_x \otimes (-1)^{\hat{n}_{\rm WS}},
    \label{eq:generalized_parity_symmetry}
\end{align}
where
\begin{equation}
     \hat{\tau}_x = \ket{+}\bra{+}-\ket{-}\bra{-},
\end{equation}
is the spatial symmetry operator, and
\begin{equation}
    (-1)^{\hat{n}_{\rm WS}} = \sum_n (-1)^n \ket{n}_{\rm WS}{\textcolor{white}{|}}_{\rm WS} \!\bra{n}
\end{equation}
is the parity operator in the WS basis.
This generalized parity symmetry partitions the WS Hilbert space into two decoupled sectors labeled by the eigenvalue of $\hat{\tau}_x \otimes (-1)^{\hat{n}_{\rm WS}}$. Since the Hamiltonian preserves this quantum number, only states belonging to the same symmetry sector can hybridize, while crossings between states from different sectors remain protected. Such crossings will hereafter be referred to as symmetry-protected crossings.
This behavior is directly reflected in the spectroscopy shown in Fig.~\ref{phi=90_180}(a,b) for $\phi=90^\circ$ ($|\beta_\text{in}|,~|\beta_\text{cross}|\neq0$) and $180^\circ$ ($|\beta_\text{in}|=0,~|\beta_\text{cross}|$ maximized), where the previously independent spectral fans become selectively hybridized. The dominant features in this regime arise from first-order inter-ladder coupling between nearby WS states, producing clear avoided crossings while preserving crossings forbidden by the selection rules. The excellent agreement between the spectroscopy and the WS-based theory overlays, calculated entirely from independently calibrated system parameters with no free-fit ones, confirms that the coupled WS framework captures the essential interaction physics
of the modulated degenerate system.

\begin{figure*}[!t]
\centering
    \includegraphics[width=1\textwidth]{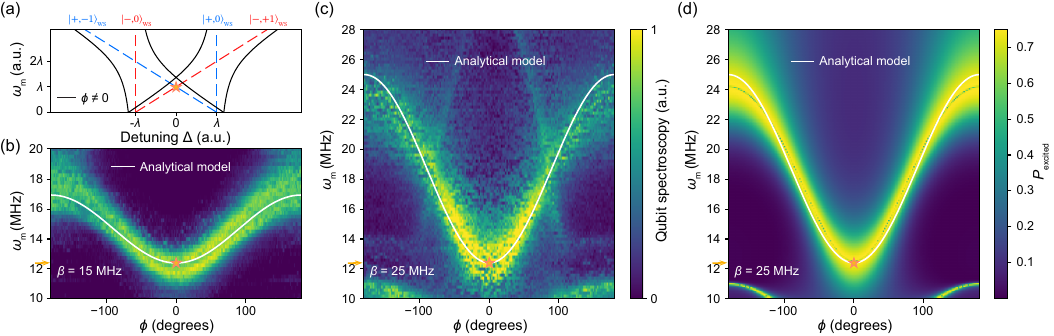}
    \vspace{-0.2cm}
	\caption{\label{fm_and_phi_scan}
            Blueshift of the symmetry-protected crossing of the first-order sidebands near $\omega_{\rm m}=\lambda$. This crossing underlies the exceptional-point (EP) and nonreciprocal physics at $\omega_0$
            in a lossy system. (a) Schematic illustration of the first-order sideband crossing. At $\phi=0$ (dashed lines), $\beta_\text{cross}=0$, so no avoided crossing occurs at $\omega_\text{m}=2\lambda$ and the protected crossing appears at $\omega_\text{m}=\lambda$ (marked by the \protect\specialstar). For finite $\phi$, this marked crossing remains symmetry-protected, but its position shifts to higher modulation frequency due to level repulsion from the avoided crossing at $\omega_\text{m}=2\lambda$ (black lines). (b,c) Qubit spectroscopy at zero detuning ($\Delta=0$) for $\beta=15$~MHz and $25$~MHz, respectively. The analytical overlay models the blueshift of the crossing as an effective two-level problem, yielding the condition $\omega_{\rm m}=\lambda+\frac{\beta^2}{4\lambda}\sin^2\frac{\phi}{2}$. (d) Numerical Floquet steady-state simulation of the qubit excited-state population, including the $\ket{11}$ state, showing the same blueshift behavior and good agreement with both the data and the simple two-level analytical model.}

\end{figure*}

This framework remains valid beyond the weak- to moderate-modulation regime. As the modulation strength increases, higher-order processes become increasingly relevant. Nevertheless, as shown in Fig.~\ref{strong_beta}, the same selection-rule structure continues to govern the spectrum:
symmetry-protected crossings remain robust even under strong modulation, while
states within the same generalized parity symmetry sector hybridize more and more, leading to visible avoided crossings between states whose sideband indices differ by two or more.
The spectroscopy at $\beta=40$~MHz with $\phi=180^\circ$ in Fig.~\ref{strong_beta} demonstrates that the coupled WS framework is not merely a perturbative picture of first-order processes, but a robust conceptual description that continues to organize the rich Floquet spectrum in the strong-modulation regime.

A particularly important feature in the Floquet spectrum is the symmetry-protected crossing between first-order WS sidebands $\ket{-,+1}_\text{WS}$ and $\ket{+,-1}_\text{WS}$ at $\Delta=0$. In a sufficiently lossy system, this protected crossing can evolve into exceptional points (EPs), giving rise to nonreciprocal transport phenomena that have attracted significant recent interest \cite{peterson2019strong,kim2021chip,Murch2024superconducting,Orsel2025,pure_gyration}. From the uncoupled WS picture in Fig.~\ref{phi=0}, one might naively expect the crossing between $\ket{+,-1}_\text{WS}$ and $\ket{-,+1}_\text{WS}$ to occur at $\omega_\text{m}=\lambda$. However, previous experimental and numerical studies consistently observed the relevant EP condition at $\omega_\text{m}>\lambda$~\cite{peterson2019strong,Orsel2025,pure_gyration}, with the crossing shifting as a function of both modulation phase and strength. Within the coupled WS framework developed above, this behavior finds a natural explanation: the protected first-order crossing originally at $\omega_\text{m}=\lambda$ is shifted by level repulsion associated with the avoided crossings at the substantially higher modulation frequency $\omega_\text{m}=2\lambda$, leading to a blueshift of its resonance condition, as illustrated schematically in Fig.~\ref{fm_and_phi_scan}(a).

To directly probe this effect, we perform qubit spectroscopy at zero detuning ($\Delta=\omega_{\rm p}-\omega_0=0$). As shown in Fig.~\ref{fm_and_phi_scan}(b), at $\phi=0$, the crossing occurs at $\omega_\text{m}=\lambda$, consistent with the decoupled WS picture, since $\beta_\text{cross}=0$. As $\phi$ increases toward $\pm180^\circ$, the crossing shifts to higher modulation frequency due to the increasing inter-ladder coupling strength $|\beta_\text{cross}|$, which enhances the level repulsion between $\ket{\pm,\mp1}_\text{WS}$ and $\ket{\mp,0}_\text{WS}$ at $\omega_\text{m}=2\lambda$. An enhanced blueshift is observed when increasing the modulation strength $\beta$ at fixed nonzero phase, as shown in Fig.~\ref{fm_and_phi_scan}(c). To determine the location of this crossing, we consider a two-level model involving only $\ket{+,0}_{\rm WS}$ and $\ket{-,+1}_{\rm WS}$, since the other pair ($\ket{-,0}_{\rm WS}$ and $\ket{+,-1}_{\rm WS}$) experiences an equivalent energy shift by symmetry, as shown in Fig.~\ref{fm_and_phi_scan}(a). The WS states coupled by $\beta_{\rm cross}$ are not equally separated in energy: in the regime of interest, where $\omega_{\rm m}\sim\lambda$, this pair is separated by $2\lambda-\omega_{\rm m}\sim\lambda$, whereas the neglected states $\ket{+,+2}_{\rm WS}$ and $\ket{-,-1}_{\rm WS}$ enter through couplings with energy separation $2\lambda+\omega_{\rm m}\sim3\lambda$. The smaller energy separation therefore makes the coupling between $\ket{-,+1}_{\rm WS}$ and $\ket{+,0}_{\rm WS}$ the dominant contribution to the level shift. In this restricted subspace, the Hamiltonian is
\begin{equation}
\hat{H}_\text{2-level}
=
\begin{pmatrix}
\omega_0-\lambda+\omega_\text{m} & \beta_{\rm cross} \\
\beta_{\rm cross}^* & \omega_0+\lambda
\end{pmatrix}.
\end{equation}
The lower eigenvalue is
\begin{equation}
E_\text{low}
=
\omega_0+\frac{\omega_\text{m}}{2}
-
\sqrt{
\left(\lambda-\frac{\omega_\text{m}}{2}\right)^2
+
|\beta_{\rm cross}|^2
}.
\end{equation}
Setting this eigenvalue equal to $\omega_0$ gives the protected crossing condition
\begin{equation}
    \omega_\text{m} = \lambda+\frac{|\beta_{\rm cross}|^2}{\lambda}
    = \lambda+\frac{\beta^2}{4\lambda}\sin^2\frac{\phi}{2},
\end{equation}
which shows good agreement with experiment, with small deviations at larger $\phi$ attributable to neglected couplings to WS states such as $\ket{+,+2}_\text{WS}$ and $\ket{-,-1}_\text{WS}$. To further validate this picture, we perform full numerical Floquet steady-state simulations of the excited-state population, defined as the total population of states in which one or both qubits are excited, including the double-excitation manifold for more accuracy. The strong agreement among experiment, analytical theory, and numerical simulation further confirms that the coupled WS framework provides both an intuitive conceptual picture and a quantitatively accurate description of the modulated degenerate system.

\begin{figure*}
    \centering
    \includegraphics[width=1\textwidth]{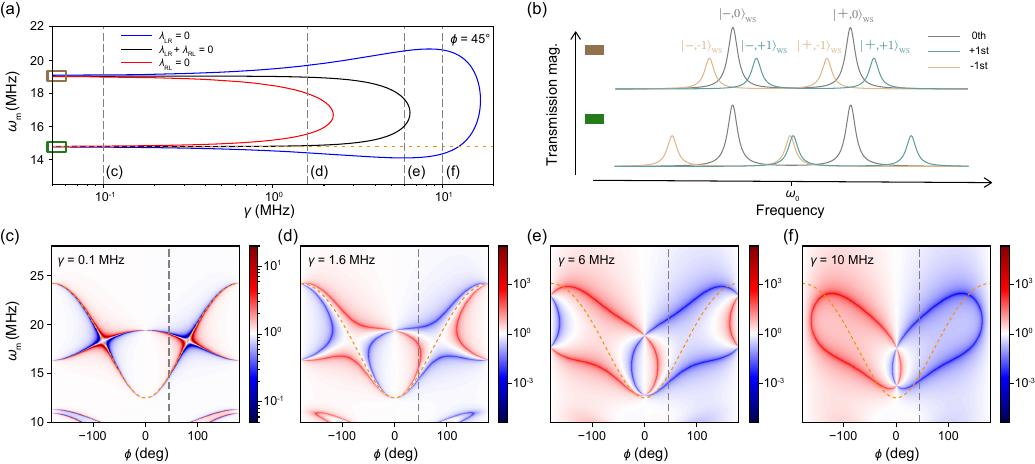}
    \caption{Relation between the symmetry-protected crossing of the first-order sidebands and nonreciprocal transport in driven-dissipative SPTM oscillators. The orange dashed lines in (a) and (c-f) indicate the location of the symmetry-protected crossing of the first-order sidebands obtained from the Floquet spectrum.
        (a) Exceptional-point (EP) conditions (blue, red) and the pure gyration condition (black) shown as a function of dissipation rate $\gamma$ for fixed modulation parameters $\beta=25~\mathrm{MHz}$, $\phi=45^\circ$. In the limit $\gamma\rightarrow0$, one set of EPs, and the corresponding pure gyration point, converge to the symmetry-protected crossing of the first-order sidebands (green rectangle). A second set of EPs and pure gyration point persist away from the crossing and originate from interference among off-resonant transmission (brown rectangle). Vertical gray dashed lines indicate the dissipation rates used in panels (c)--(f). (b) Schematic illustration of the types of configurations responsible for nonreciprocal transport at $\omega_0$: near the symmetry-protected crossing (bottom), where the resonant first-order sidebands dominate the response; and away from the crossing (top), where the net nonreciprocity is determined by the residual contributions of multiple off-resonant sidebands.
        (c)–(f) Magnitude contrast between the effective couplings, $|\lambda_\text{LR}/\lambda_\text{RL}|$, in the $\phi$--$\omega_{\rm m}$ plane for dissipation rates (c) $\gamma=0.1~\mathrm{MHz}$, (d) $1.6~\mathrm{MHz}$, (e) $6~\mathrm{MHz}$, and (f) $10~\mathrm{MHz}$. At small dissipation, the resonant branch of EPs emerges from the symmetry-protected crossing (orange dashed line) while the non-resonant branch remains largely disconnected. As $\gamma$ increases, the resonant EPs move away from the crossing, and the resonant and off-resonant transport pathways become less distinct. At sufficiently large dissipation, these EPs develop the characteristic ring structure previously observed in Ref.~\cite{pure_gyration}.} 
        \label{harmonic_oscillator}
\end{figure*}

\begin{figure*}
    \centering
    \includegraphics[width=1\textwidth]{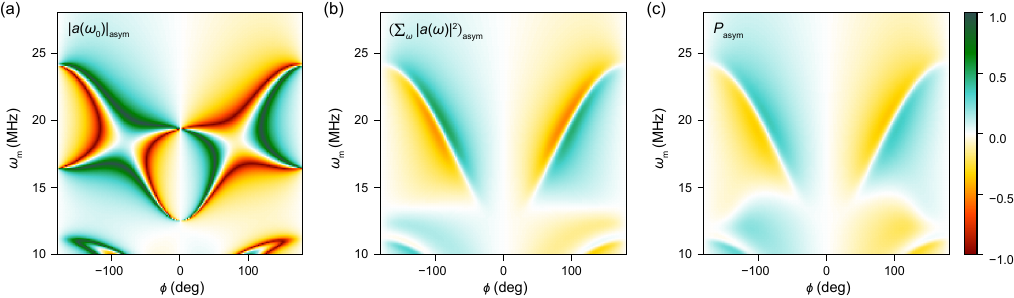}
    \caption{Nonreciprocity of different physical observables ($\beta=25~\mathrm{MHz}$, $\gamma=1.6~\mathrm{MHz}$). (a) Oscillator-field amplitude
    $|a(\omega_0)|$.
    (b) Total oscillator photon number
    $\sum_{\omega} |a(\omega)|^2$. (c) Qubit excited-state population
    $P$.
    All panels show the normalized asymmetry under reversal of the modulation phase. The field amplitude exhibits strong signatures of both the resonant and non-resonant exceptional-point branches identified in Fig.~\ref{harmonic_oscillator}. The qubit population exhibits behavior qualitatively similar to the total oscillator photon number, with finite nonreciprocity concentrated near the resonant branch associated with the symmetry-protected crossing, while the non-resonant branch is largely suppressed. In the weak-probe limit, the qubit population approaches the oscillator photon number, while at finite probe strength qubit saturation induces broadening (see Fig.~\ref{fig:nonreciprocities_drive_strength} in Appendix~\ref{app:extendedSims}). 
    } 
        \label{observables}
\end{figure*}

\section{Dissipation and Nonreciprocity}\label{sec:nonreciprocity}

So far, our discussion has focused on the Floquet spectrum of the closed system. Within the single-excitation manifold, this Hamiltonian description provides a unified framework for understanding both oscillator and qubit implementations, including the emergence and tunability of the symmetry-protected crossing discussed in Fig.~\ref{fm_and_phi_scan}. However, the spectrum of the Floquet Hamiltonian alone does not determine the transport response of the system. Motivated by the long-standing interest in nonreciprocal devices based on spatiotemporally modulated oscillators \cite{peterson2019strong,kim2021chip,Murch2024superconducting,Orsel2025,pure_gyration}, we now extend our analysis to the driven-dissipative regime. In this setting, the relevant question is no longer solely where the Floquet eigenstates occur, but how they manifest in the driven response of the system. We describe this regime using coupled-mode theory for the oscillator system and a Floquet--Lindblad master equation for the qubit system, allowing us to connect the underlying Floquet spectrum to the experimentally accessible steady-state response. This driven-dissipative framework establishes a direct connection between the symmetry-protected crossings and experimentally relevant nonreciprocal transport phenomena.

At the same time, the qubit platform introduces additional physics beyond the oscillator case. While weak driving remains well described within the same single-excitation framework, stronger driving leads to saturation effects absent in harmonic oscillators, as the qubit anharmonicity suppresses access to higher-excitation levels. It is therefore natural to ask which aspects of Floquet nonreciprocity carry over from oscillators to qubits, and which are modified by the underlying nonlinearity.

We begin by examining nonreciprocal transport in the modulated oscillator system, which has served as the canonical platform for studying such phenomena. The system is probed at $\omega_0$ with a coherent drive and subject to a uniform dissipation rate $\gamma$ (see Appendix~\ref{sec:Field_Nonreciprocity} for details). To characterize the transport response, it is standard to introduce an effective Hamiltonian $\hat{H}_{\rm eff}$ \cite{peterson2019strong,Orsel2025,pure_gyration}, which relates the oscillator-field amplitudes at the probe frequency to the input drive:
\begin{align}
    (\omega_0 - \hat{H}_{\rm eff})\ket{a(\omega_0)} = \ket{\varepsilon(\omega_0)} ,
\end{align}
where $\ket{a(\omega_0)}$ and $\ket{\varepsilon(\omega_0)}$ represent the oscillator-field amplitudes and input drive at $\omega_0$, respectively:
\begin{align}
    \ket{a(\omega_0)} &= a_{\text{L}}(\omega_0)\ket{L} + a_{\text{R}}(\omega_0)\ket{R} \\
    \ket{\varepsilon(\omega_{0})} &= \varepsilon_{\text{L}}(\omega_0)\ket{L} + \varepsilon_{\text{R}}(\omega_0)\ket{R},
\end{align}
where $\ket{L}, \ket{R}$ label the left and right oscillator modes. The effective directional couplings $\lambda_\text{LR}$ and $\lambda_\text{RL}$ are defined by off-diagonal elements of $\hat{H}_{\rm eff}$:
\begin{align}
    \lambda_{\rm LR} = \bra{L}\hat{H}_{\rm eff}\ket{R}, \quad \lambda_{\rm RL} = \bra{R}\hat{H}_{\rm eff}\ket{L}.
\end{align}
They describe transmission through the device at the probe frequency from right to left and left to right, respectively, including contributions from scattering into and out of the sidebands. Exceptional points (EPs) occur when either $\lambda_\text{LR}$ or $\lambda_\text{RL}$ vanishes, corresponding to complete suppression of transmission in one direction. The pure gyration condition is given by $\lambda_\text{LR}+\lambda_\text{RL}=0$, indicating a $\pi$ phase nonreciprocity and exactly matched magnitude in transmission. As we will show below, however, these conditions characterize the response only at the probe frequency and do not imply comparably strong nonreciprocity in the total transmitted power, where the directional contrast can be substantially reduced.

To understand the origin of these special points, we first consider the weak-dissipation regime. In the lossless limit, Hermiticity enforces reciprocal transmission at the probe frequency, while finite loss enters as an anti-Hermitian perturbation that permits a directional response. Fig.~\ref{harmonic_oscillator}(a) shows the locations of the EPs and pure gyration points as functions of $\gamma$ for fixed modulation parameters $\beta$ and $\phi$.

As $\gamma\rightarrow0$, one branch of EPs and the associated pure gyration points converge to the symmetry-protected crossing identified in Fig.~\ref{fm_and_phi_scan}. This behavior can be understood from the transmission pathways illustrated schematically in Fig.~\ref{harmonic_oscillator}(b). Near the symmetry-protected crossing, the WS sidebands $\ket{+,-1}_{\rm WS}$ and $\ket{-,+1}_{\rm WS}$ become simultaneously resonant with the probe and dominate the transmission. In this regime, the relevant eigenvalue splitting becomes comparable to the loss rate, so the effect of dissipation can no longer be treated perturbatively. Dissipation then converts the direction-dependent phases of the sideband-mediated coupling amplitudes (equivalent to a synthetic magnetic field as shown in Fig.~\ref{WS_schematic}(c)) into direction-dependent interference, producing a strong nonreciprocal response and giving rise to the crossing-associated branch of EPs and pure gyration points \cite{pure_gyration}.

Fig.~\ref{harmonic_oscillator}(a) also reveals a second branch of EPs and pure gyration points that remains separated from the symmetry-protected crossing even as $\gamma\rightarrow0$. In this regime, all Floquet sidebands remain off resonance, so dissipation modifies each contribution only perturbatively. Nevertheless, the probe-frequency field is a coherent sum over multiple sideband-mediated transmission pathways. Destructive interference among these paths can cancel the leading reciprocal component, leaving the loss-induced antisymmetric response as the dominant contribution. This cancellation produces a non-resonant branch of EPs and pure gyration points that is not associated with a symmetry-protected crossing. In the small-$\gamma$ limit, absolute transmission levels are dramatically different between the two branches (see Appendix~\ref{sec:Field_Nonreciprocity} and Fig.~\ref{fig:nonreciprocities_unormalized} for details).

The evolution of these features in the $\phi$--$\omega_{\rm m}$ plane is shown in Fig.~\ref{harmonic_oscillator}(c)--(f), where EPs correspond to divergences in $|\lambda_\text{LR}/\lambda_\text{RL}|$.
For small dissipation, the resonant branch closely follows the protected crossing while the non-resonant branch remains disconnected from it. As $\gamma$ increases, the resonant EPs move away from the crossing and the distinction between the two branches becomes less pronounced. At sufficiently large dissipation, the EPs develop the characteristic ring-like structure previously observed in Ref.~\cite{pure_gyration}.

The manifestation of nonreciprocity depends strongly on the observable being considered. In particular, the effective-Hamiltonian description in terms of $\lambda_{\rm LR}$ and $\lambda_{\rm RL}$ characterizes the linear response at the probe frequency, but does not by itself capture nonreciprocity in quantities such as the total photon number or qubit excited-state population. To compare these different observables systematically, we define the normalized asymmetric component of a general observable $\hat{O}$ as
\begin{equation}
    O_{\rm asym}
    =
    \frac{O_{\rm LR}-O_{\rm RL}}
    {O_{\rm LR}+O_{\rm RL}},
\end{equation}
where $O_{\rm ab}$ denotes the period-averaged response of $\hat{O}$ on site $\rm a=L,R$ given a probe on site $\rm b=R,L$, i.e., the response of two opposite propagation directions. For the present system, reversing the modulation phase, $\phi\rightarrow-\phi$, reverses the synthetic gauge field and exchanges the two propagation directions. The normalized asymmetric component can therefore be evaluated equivalently as
\begin{equation}
    O_{\rm asym}
    =
    \frac{O_{\rm LR}(\phi)-O_{\rm LR}(-\phi)}
    {O_{\rm LR}(\phi)+O_{\rm LR}(-\phi)}.
\end{equation}
Normalization by the sum makes this quantity dimensionless and expresses the directional difference relative to the overall response magnitude, allowing meaningful comparison across different observables and parameter regimes. Fig.~\ref{observables} compares $O_{\rm asym}$ for the oscillator-field amplitude $|a(\omega_0)|$, the total oscillator photon number $\sum_{\omega}|a(\omega)|^2$, and the single-qubit excited-state population $P = \langle \hat{P} \rangle$, where $\hat{P}=\hat{\sigma}_+\hat{\sigma}_-$, with the probe frequency fixed at $\omega_0$ and under the same dissipation rate as in Fig.~\ref{harmonic_oscillator}(d) (see Appendix~\ref{app:QubitFloquetLindblad} for calculation details).

We first consider the normalized asymmetric component of the oscillator field at $\omega_0$, the observable directly characterized by the effective couplings $\lambda_{\rm LR}$ and $\lambda_{\rm RL}$. Fig.~\ref{observables}(a) shows the asymmetry of $|a(\omega_0)|$, which exhibits signatures of both the resonant and non-resonant branches identified in Fig.~\ref{harmonic_oscillator}. For the qubit system, however, the experimentally relevant observable is the excited-state population rather than the coherent response at a single frequency. In the weak-excitation limit, its linear oscillator analogue is the total photon number. Figs.~\ref{observables}(b) and \ref{observables}(c) show the corresponding asymmetric components of the oscillator photon number and the qubit population, respectively.

Unlike the linear response at $\omega_0$, both the total oscillator photon number and the qubit population are sideband-integrated observables whose asymmetry is dominated by the resonant branch associated with the symmetry-protected crossing, while the non-resonant branch is strongly suppressed. Near the crossing, resonant Floquet sidebands acquire large occupation, allowing their directional asymmetry to remain visible in the total photon number and qubit population. Away from the crossing, all sidebands remain off resonance, and weak dissipation produces only a perturbative directional correction to a finite reciprocal background. Although destructive interference can still strongly suppress the transmission at the probe frequency, it cannot simultaneously cancel the intensities summed over all Floquet sideband frequencies, as shown in Appendix~\ref{sec:nonreciprocity_photon_number}. Strong photon-number and population nonreciprocity is consequently confined primarily to the linewidth-scale region around the symmetry-protected crossing, where dissipation becomes non-perturbative. Even along the resonant branch, the total oscillator photon number and qubit population exhibit weaker nonreciprocity than the probe-frequency oscillator field, as contributions from the remaining Floquet sidebands reduce the overall directional asymmetry.

\section{Conclusion}

In conclusion, we have experimentally realized a spatiotemporally modulated dimer using two coupled superconducting qubits and developed a general Wannier--Stark (WS) framework for understanding its Floquet eigenspectrum. By expressing the system as two coupled WS ladders formed in the hybridized eigenbasis of the static coupling, we obtain a description with simple level structure and selection rules governed by a generalized parity symmetry, which distinguish symmetry-protected crossings from avoided crossings. This description remains valid even in the strong-modulation regime. The excellent agreement between the measured spectroscopy and theoretical predictions, without free-fit parameters, demonstrates that the WS framework in the hybridized eigenbasis of the static coupling provides both an intuitive conceptual picture and a quantitatively accurate description of the modulated degenerate system.

We further establish a connection between the Hamiltonian eigenspectrum and nonreciprocal transport by incorporating internal loss and input-output coupling. For harmonic oscillator dimers, we identify two types of configurations responsible for exceptional points and pure gyration: a resonant branch associated with the symmetry-protected crossing and a non-resonant branch separated from it. While these configurations become difficult to distinguish at larger dissipation, their distinct origins are revealed in the low-loss limit.

Finally, we show that the manifestation of nonreciprocity depends critically on the observable being considered. Unlike the linear response at $\omega_0$, which exhibits strong nonreciprocity both at resonant and non-resonant branches, the total oscillator photon number and qubit excited-state population exhibit strong nonreciprocity primarily near the symmetry-protected crossing. This distinction demonstrates that nonreciprocity in sideband-integrated observables cannot be inferred directly from the effective non-Hermitian description of linear transmission. Together, our results provide a unified framework for understanding Floquet spectra and nonreciprocal responses in spatiotemporally modulated oscillator and qubit systems, establishing a foundation for extending spatiotemporal modulation to more general quantum systems.

\vspace{12 pt}

\begin{acknowledgements} 
This project was supported in part by ARO (Grant No. W911NF-23-1-0219).
A.K. and Z.T. were supported in part by 
NSF (Grant No. PHY2047732), 
AFOSR (Grant No. FA9550-21-1-0129), 
NSF QLCI (Grants No. OMA-2120757 and OSI-2553574), 
the University of Maryland, 
and the Maryland Quantum Materials Center.
A.F.~and A.V.G.~were supported in part by ARL (W911NF-24-2-0107), NSF RQS (award No.~2553574), DoE ASCR Quantum Testbed Pathfinder program (award No.~DE-SC0024220), ONR MURI,  NSF STAQ program, AFOSR MURI,  DARPA SAVaNT ADVENT,  and NQVL:QSTD:Design:FTL. A.F.~and A.V.G.~also acknowledge support from the U.S.~Department of Energy, Office of Science, National Quantum Information Science Research Centers, Quantum Systems Accelerator (award No.~DE-SCL0000121) and from the U.S.~Department of Energy, Office of Science, Accelerated Research in Quantum Computing, Fundamental Algorithmic Research toward Quantum Utility (FAR-Qu). Y.-X.W.~acknowledges support from a QuICS Hartree Postdoctoral Fellowship. B.-S.P.~and C.-H.W.~were supported in part by the National 
Science and Technology Council, Taiwan (Grants 
No.~111-2112-M-002-049-MY3 and No.~114-2112-M-002-021-MY3). C.-H.W.~also acknowledges support from National Taiwan University (Grants No.~114L895001 and No.~115L893701), the NTU Eminence Scholar Fellowship, and the Physics Division, National Center for Theoretical Sciences, Taiwan.

We thank Violet Workman, Taylor Hughes, Anushya Chandran, and Nathan Schine for helpful discussions.
\end{acknowledgements}

\vspace{20pt}

\appendix

\section{Floquet Formalism and the Extended Zone Picture}\label{app:FloquetFormalism}
\label{sec:Floquet_Formalism}
In this section we define the Floquet Hamiltonian governing SPTM dimers.
We consider the single-excitation manifold of the two-site system, spanned by $\{\ket{L}=\ket{10},\ket{R}=\ket{01}\}$. In this basis,
\begin{align}
\hat{H}(t) =
\begin{pmatrix}
\omega_0 + \beta\cos(\omega_\text{m}t - \phi/2) & \lambda \\
\lambda & \omega_0 + \beta\cos(\omega_\text{m}t + \phi/2)
\end{pmatrix},
\end{align}
where $\omega_0$ is the bare frequency, $\lambda$ is the static inter-site coupling, and $\beta$, $\omega_\text{m}$, and $\phi$ are the modulation amplitude, frequency, and phase. The same Hamiltonian also describes two coupled linear resonator modes subject to the same modulation pattern, so the following Floquet analysis applies to both qubits in the single-excitation regime and oscillators. 

The Fourier expansion of our single-excitation Hamiltonian $\hat{H}(t)=\sum_n \hat{H}^{(n)}e^{in\omega_{\rm m} t}$ has only the following nonzero components:
\begin{align}
\hat{H}^{(0)} &=
\begin{pmatrix}
\omega_0 & \lambda \\
\lambda & \omega_0
\end{pmatrix}, &
\hat{H}^{(\pm 1)} &=
\begin{pmatrix}
\frac{\beta}{2}e^{\mp i\phi/2} & 0 \\
0 & \frac{\beta}{2}e^{\pm i\phi/2}
\end{pmatrix}.
\end{align}
The corresponding extended zone Floquet Hamiltonian can be written as
\begin{equation}
\begin{aligned}
    \hat{\mathcal{H}} &= \omega_0\hat{\mathbb{I}} + \tilde{\mathcal{H}}, \\
\tilde{\mathcal{H}}&= \lambda \hat{\tau}_x + \omega_{\rm m} \hat{n}
+ \beta_{\rm in} \hat{\mathbb{I}}\otimes(\hat{T} + \hat{T}^\dagger) \\
&\quad + \beta_{\rm cross} \hat{\tau}_z \otimes (\hat{T} - \hat{T}^\dagger), 
\end{aligned}
\label{eq:FloquetHamiltonian}
\end{equation}
where $\hat{\tau}_x=\ket{L}\!\bra{R}+\ket{R}\!\bra{L}$ and $\hat{\tau}_z=\ket{L}\!\bra{L}-\ket{R}\!\bra{R}$. The sideband number operator $\hat{n}$ and translation operator $\hat{T}$ are defined as
\begin{align}
    \hat n=\sum_{n=-\infty}^{\infty}n\ket{n}\!\bra{n},
    \qquad
    \hat T=\sum_{n=-\infty}^{\infty}\ket{n+1}\!\bra{n}.
\end{align}
The Floquet eigenvalue problem is
\begin{align}
\hat{\mathcal{H}}\ket{u_{\pm,k}} = (\epsilon_\pm + k\omega_{\rm m})\ket{u_{\pm,k}},
\end{align}
where $k$ labels the sideband translation and the signs label the two distinct Wannier--Stark ladders. The phase convention for the eigenstates is chosen such that the $\pm$ ladders are translationally invariant, while the generalized parity symmetry defined in Eq.~\eqref{eq:generalized_parity_symmetry} decouples the eigenstates into distinct subspaces with eigenvalues $\pm (-1)^{k}$:
\begin{align}
(\hat{\mathbb{I}}\otimes\hat T)\ket{u_{\pm,k}} &= \ket{u_{\pm,k+1}},
\label{eq:translation_symmetry} \\
\hat{\tau}_x \otimes (-1)^{\hat{n}_{\rm WS}}\ket{u_{\pm,k}} &= \pm (-1)^{k} \ket{u_{\pm,k}}.
\label{eq:state_phase_convention}
\end{align}
For $\phi=0$, these states reduce to the Wannier--Stark ladder states $\ket{\pm,k}_{\rm WS}$, with $\epsilon_\pm=\omega_0\pm\lambda$.

The shifted Floquet Hamiltonian $\tilde{\mathcal{H}} = \hat{\mathcal{H}} - \omega_0\hat{\mathbb{I}}$ has a particle-hole symmetry. Define the shifted quasienergies $\tilde\epsilon_\pm=\epsilon_\pm-\omega_0$ and the unitary
\begin{align}
\hat{\mathcal{U}} = \hat{\tau}_z \otimes \sum_{n=-\infty}^{\infty} (-1)^n \ket{-n}\!\bra{n},
\end{align}
which yields the following particle-hole symmetry:
\begin{align}
\hat{\mathcal{U}}^\dagger \tilde{\mathcal{H}}^* \hat{\mathcal{U}} = -\tilde{\mathcal{H}}.
\end{align}
Consequently, the Floquet eigenvalues can be chosen to satisfy
\begin{align}
\tilde{\epsilon}_{-} &= -\tilde{\epsilon}_{+}. \label{eq:ParticleHoleSymmetryQuasiEnergy}
\end{align}
With the translation symmetry given in Eq.~\eqref{eq:translation_symmetry} and the phase choice $\hat{\mathcal{U}}\ket{u_{\pm,0}}^*=\ket{u_{\mp,0}}$, the Floquet eigenstates satisfy
\begin{align}
\hat{\mathcal{U}}\ket{u_{\pm,k}}^*=(-1)^k\ket{u_{\mp,-k}} .
\label{eq:ParticleHoleGauge}
\end{align}

Together with the selection rules discussed in the main text, particle-hole symmetry produces protected crossings at the bare frequency. From Eq.~\eqref{eq:generalized_parity_symmetry}, $\ket{u_{+, -\ell}}$ and $\ket{u_{-, \ell}}$ are decoupled because they have distinct eigenvalues with respect to the generalized parity symmetry operator; therefore, the two states can cross without opening a gap. We define the $\ell$-th order crossing by the condition
\begin{align}
    \tilde\epsilon_{\pm} = \pm \ell\omega_{\rm m}.
\end{align}
These protected crossings are the resonant structure responsible for the strong nonreciprocal effects derived in Appendix~\ref{sec:Field_Nonreciprocity}.

The same Hamiltonian also has parity-time symmetry,
\begin{align}
(\hat{\tau}_x\otimes \hat{\mathbb{I}}) \tilde{\mathcal{H}}^* (\hat{\tau}_x\otimes \hat{\mathbb{I}}) = \tilde{\mathcal{H}}.
\end{align}
Thus, with the same phase convention as in Eq.~\eqref{eq:ParticleHoleGauge}, the Floquet eigenstates satisfy
\begin{align}
(\hat{\tau}_x\otimes\hat{\mathbb{I}})\ket{u_{\pm,k}}^* = \pm \ket{u_{\pm,k}} .
\label{eq:PTGauge}
\end{align}
The parity-time symmetry will play a crucial role in Appendix~\ref{sec:nonreciprocity_photon_number}, by limiting the nonreciprocity of photon number to the symmetry-protected crossings.

\section{Nonreciprocity and Symmetry-Protected Crossings}
\label{sec:Field_Nonreciprocity}
Building on the symmetry analysis above, we now show how weak dissipation
produces a nonreciprocal linear response at the probe frequency. We consider the oscillator
realization, which describes the weak-drive linear-response limit of the qubit
system. In the absence of dissipation, Hermiticity enforces reciprocal
probe-frequency transmittance. Finite dissipation removes this constraint and
introduces a directional correction.

We will show that this correction becomes important in two regimes. Near a
symmetry-protected crossing, the detuning from the crossing becomes
comparable to the loss rate, so dissipation can no longer be treated
perturbatively. Far from the crossing, appreciable relative nonreciprocity can
also arise when destructive interference cancels the reciprocal component of linear response at the probe frequency, leaving the dissipation-induced
contribution dominant. The derivation below quantifies both mechanisms and
obtains the corresponding pure gyration and exceptional-point conditions.

In the oscillator system, the system dynamics are governed by the coupled-mode equations,
\begin{align}
    i\frac{d}{dt}\ket{a(t)}
    &=\left(\hat{H}(t)-i\frac{\gamma}{2}\hat{\mathbb{I}}\right)\ket{a(t)}
    +\ket{\varepsilon(t)},
    \label{eq:coupled-mode-equation}
\end{align}
\begin{align}
    \ket{a(t)} &= \sum_{j=\mathrm{L},\mathrm{R}} a_j(t)\ket{j}, \quad
    \ket{\varepsilon(t)} = \sum_{j=\mathrm{L},\mathrm{R}} \varepsilon_j(t)\ket{j},
\end{align}
where $a_j(t) = \langle\hat{a}_j(t)\rangle$ represents the coherent amplitude of the oscillator at site $j$, $\varepsilon_j(t)$ represents the incident drive at site $j$, and $\gamma$ is the uniform external loss rate. Equation~\eqref{eq:coupled-mode-equation} follows directly from taking the expectation value of the Heisenberg–Langevin equation with zero-mean noise. A monochromatic probe at $\omega_{\rm p}$ generates Floquet sidebands,
\begin{align}
    \ket{a(t)}
    =\sum_n \ket{a(\omega_{\rm p}-n\omega_{\rm m})}
    e^{-i(\omega_{\rm p}-n\omega_{\rm m})t}. \label{eq:Floquet_Sideband_Expansion}
\end{align}
Collecting the sideband amplitudes as
\begin{align}
    \ket{\alpha(\omega_{\rm p})}
    &=\sum_n\ket{a(\omega_{\rm p}-n\omega_{\rm m})}\otimes\ket n, \\
    \ket{\xi(\omega_{\rm p})}
    &=\ket{\varepsilon(\omega_{\rm p})}\otimes\ket0,
\end{align}
and writing $\Delta = \omega_{\rm p} - \omega_0$, we obtain
\begin{align}
    \left(
    \tilde{\mathcal H}
    -\Delta\hat{\mathbb I}
    -i\frac{\gamma}{2}\hat{\mathbb I}
    \right)
    \ket{\alpha(\omega_{\rm p})}
    =-\ket{\xi(\omega_{\rm p})}.
\end{align}
We define the Floquet Green's function $\hat{\mathcal{G}}(\omega_{\rm p})$ as
\begin{align}
    \hat{\mathcal{G}}(\omega_{\rm p})
    &=\left(
    \tilde{\mathcal H}
    -\Delta\hat{\mathbb I}
    -i\frac{\gamma}{2}\hat{\mathbb I}
    \right)^{-1},
    \label{eq:Greens_func}
\end{align}
which relates the input drive amplitudes $\varepsilon_{j'}$ to the sideband amplitudes at site $j$:
\begin{align}
    a_j(\omega_{\rm p}-n\omega_{\rm m})
    =-\sum_{j'} \bra{j,n}\hat{\mathcal{G}}(\omega_{\rm p})\ket{j',0}\,\varepsilon_{j'}(\omega_{\rm p}).
\end{align}
The linear response at $\omega_{\rm p}$ can be characterized by the $n=0$ block, which we denote as the $2\times 2$ matrix $\hat{G}$, with matrix elements given by
\begin{align}
    G_{jj'}(\omega_{\rm p})
    &=\bra{j,0}\hat{\mathcal{G}}(\omega_{\rm p})\ket{j',0}, \\
    a_j(\omega_{\rm p}) &= -\sum_{j'}G_{jj'}\varepsilon_{j'}(\omega_{\rm p}).
    \label{eq:GreensFunc}
\end{align}
The matrix elements of $\hat{G}$ can be obtained from a spectral decomposition of the Floquet Hamiltonian $\tilde{\mathcal{H}}$:
\begin{align}
G_{jj'}
&=\sum_{\nu=\pm}\sum_k
\frac{M_{jj'}^{(\nu,k)}}
{\tilde\epsilon_\nu+k\omega_{\rm m}-\Delta-i\gamma/2}, \\
M_{jj'}^{(\nu,k)}
&=\braket{j,0|u_{\nu,k}}\braket{u_{\nu,k}|j',0}.
\label{eq:GreensFuncMatrixElement}
\end{align}
This expression shows that the linear response at the probe frequency is a coherent sum over Floquet paths. Each term corresponds to transmission through a Floquet sideband, with a transmission amplitude determined by a Lorentzian lineshape centered at the corresponding Floquet quasienergy and a Floquet residue $M_{j j'}^{(\nu, k)}$ characterizing the overlap between the Floquet eigenmodes and the local input-output modes.
Nonreciprocity in the linear response at the probe frequency emerges when these paths interfere differently in opposite directions.
The connection to the effective Hamiltonian used in the main text is
\begin{align}
    \hat{H}_{\rm eff}=\omega_{\rm p}\hat{\mathbb I}+\hat{G}^{-1}.
\end{align}
For a two-site response matrix,
\begin{align}
\lambda_{\rm LR}=-\frac{G_{\rm LR}}{\det \hat{G}},
\qquad
\lambda_{\rm RL}=-\frac{G_{\rm RL}}{\det \hat{G}}.
\end{align}
For $\det \hat{G}\neq0$, the pure gyration condition $\lambda_{\rm LR}=-\lambda_{\rm RL}$ is equivalent to
\begin{align}
    G_{\rm LR}+G_{\rm RL}=0,
\end{align}
and the exceptional-point conditions $\lambda_{\rm LR} = 0$ or $\lambda_{\rm RL} = 0$ become
\begin{align}
    G_{\rm LR}=0
    \quad\text{or}\quad
    G_{\rm RL}=0.
\end{align}
    
For the remainder of the manuscript, we focus on the nonreciprocity generated when probing the system at the bare qubit frequency, i.e., $\Delta=0$. In this regime, particle-hole symmetry pairs the $(+,k)$ and $(-,-k)$ contributions. Equations~\eqref{eq:ParticleHoleSymmetryQuasiEnergy} and \eqref{eq:ParticleHoleGauge} provide the pairings of denominators and numerators, respectively:
\begin{align}
    \tilde{\epsilon}_- - k\omega_{\rm m} - i\gamma/2 &=  - (\tilde{\epsilon}_+ + k\omega_{\rm m} - i\gamma/2)^*, \\
    M_{jj'}^{(-,-k)} &=-\left(M_{jj'}^{(+,k)}\right)^* \text{ for $j\neq j'$}.
\end{align}
Together, they give the $\Delta = 0$ form of the Green's function:
\begin{align}
G_{\rm LR}
&=2\mathrm{Re}\left(\sum_k
\frac{M_{\rm LR}^{(+,k)}}{\tilde\epsilon_+ + k\omega_{\rm m}-i\gamma/2}\right), \\
G_{\rm RL}
&=2\mathrm{Re}\left(\sum_k
\frac{M_{\rm RL}^{(+,k)}}{\tilde\epsilon_+ + k\omega_{\rm m}-i\gamma/2}\right).
\label{eq:ProbeFrequencyPHForm}
\end{align}
Further simplifying Eq.~\eqref{eq:ProbeFrequencyPHForm} using $M_{\rm RL}^{(+,k)}=(M_{\rm LR}^{(+,k)})^*$ shows that the reciprocal and nonreciprocal response components are determined by the real and imaginary parts of $M_{\rm LR}^{(+,k)}$.

We now consider the nonreciprocity of the $\Delta = 0$ linear response near an $\ell$-th order symmetry-protected crossing, formally $\tilde\epsilon_{\pm} \approx \pm \ell \omega_{\rm m}$. We define the local detuning as
\begin{align}
    \delta^{(\ell)}=\pm(\tilde\epsilon_{\pm} \mp \ell\omega_{\rm m}) \sim \gamma.
    \label{eq:local_detuning}
\end{align}
For small $\gamma$, we retain the resonant pair and treat all other sidebands as a smooth background. We assume $\mathrm{Re}(M_{\rm LR}^{(+, -\ell)})\neq0$ at fixed Hamiltonian parameters and retain the leading nonvanishing order in $\gamma$. Narrow neighborhoods of zeros of $\mathrm{Re}(M_{\rm LR}^{(+, -\ell)})$ are excluded, since neglected terms can become comparable to the leading contribution and a higher-order treatment is needed to locate the pure-gyration point. This gives the pure-gyration condition:
\begin{align}
    0 = G_{\rm LR}+G_{\rm RL}
    &\approx
    \frac{4\delta^{(\ell)}\,\mathrm{Re}\left(M_{\rm LR}^{(+, -\ell)}\right)}{(\delta^{(\ell)})^2+\gamma^2/4}
    +B_{\rm bg}, \\
    B_{\rm bg} &= 4\sum_{k\neq -\ell} \left(\frac{\mathrm{Re}(M_{\rm LR}^{(+, k)})}{\tilde{\epsilon}_+ + k\omega_{\rm m} }\right).
\end{align}
Therefore, when $\mathrm{Re}\left(M_{\rm LR}^{(+, -\ell)}\right)$ and $B_{\rm bg}$ are nonzero, the pure-gyration point occurs at
\begin{align}
    \delta_{\rm G}^{(\ell)}
    \approx
    -\frac{B_{\rm bg}\gamma^2}{16\mathrm{Re}\left(M_{\rm LR}^{(+, -\ell)}\right)}
    =\mathcal O(\gamma^2).
\end{align}
The pure-gyration point is displaced only quadratically in the linewidth because the resonant contribution is singular: an arbitrarily small detuning can compensate the smooth background as $\gamma\to0$.

The exceptional-point conditions depend on the individual directional amplitudes. The resonant contribution gives
\begin{align}
G_{\rm LR}
&\approx
\frac{2\delta^{(\ell)}\,\mathrm{Re}\left(M_{\rm LR}^{(+, -\ell)}\right)-\gamma\,\mathrm{Im}\left(M_{\rm LR}^{(+, -\ell)}\right)}
{(\delta^{(\ell)})^2+\gamma^2/4}, \\
G_{\rm RL}
&\approx
\frac{2\delta^{(\ell)}\,\mathrm{Re}\left(M_{\rm LR}^{(+, -\ell)}\right)+\gamma\,\mathrm{Im}\left(M_{\rm LR}^{(+, -\ell)}\right)}
{(\delta^{(\ell)})^2+\gamma^2/4}.
\end{align}
For $\mathrm{Re} \left(M_{\rm LR}^{(+, -\ell)}\right)\neq0$, the EPs occur at
\begin{align}
    \delta_{\rm LR}^{(\ell)}
    \approx
    -\delta_{\rm RL}^{(\ell)}
    \approx
    \frac{\gamma}{2}\frac{\mathrm{Im}\left(M_{\rm LR}^{(+, -\ell)}\right)}{\mathrm{Re}\left(M_{\rm LR}^{(+, -\ell)}\right)}
    =\mathcal O(\gamma).
    \label{eq:Resonance_EP_Condition}
\end{align}
Thus, the EPs split linearly from the protected crossing, whereas the pure-gyration point shifts only at order $\gamma^2$.

While the symmetry-protected crossing produces strong nonreciprocity in the $\Delta = 0$ linear response, additional pure gyration points and EPs can occur far from a symmetry-protected crossing. If all sidebands are far detuned,
\begin{align}
    |\tilde\epsilon_{\pm} \mp \ell\omega_{\rm m}|\gg\gamma \text{ for all } \ell,
\end{align}
the reciprocal and nonreciprocal components of $G$ can be expressed as
\begin{align}
\frac{1}{2}(G_{\rm LR}+G_{\rm RL})
&\approx
2\sum_{k} \frac{\mathrm{Re} \left(M_{\rm LR}^{(+,k)}\right)}{\tilde\epsilon_+ + k\omega_{\rm m}},
\label{eq:NonResonanceCancellation} \\
\frac{1}{2}(G_{\rm LR} - G_{\rm RL})
&\approx
-\gamma\sum_{k}\frac{\mathrm{Im}\left(M_{\rm LR}^{(+,k)}\right)}{(\tilde\epsilon_+ + k\omega_{\rm m})^2}.
\label{eq:asymetric_component_non_resonant}
\end{align}
Note that Eq.~\eqref{eq:NonResonanceCancellation} is independent of $\gamma$, while Eq.~\eqref{eq:asymetric_component_non_resonant} scales linearly with $\gamma$. A pure gyration point emerges when the expression in Eq.~\eqref{eq:NonResonanceCancellation} vanishes, corresponding to destructive interference of the dominant reciprocal transmission and leaving the loss-induced nonreciprocal transmission as the leading response. The resulting absolute transmission is then weak, even though its relative directional contrast can be large.

While the above discussion applies to general Hamiltonian parameters, it is helpful to examine the parameter dependence of the Green's function in the perturbative regime. We can expand the Floquet states perturbatively in $\beta_{\rm cross}$, assuming $|\beta_{\rm cross}|\ll \mathrm{min}(|2\lambda - \omega_{\rm m}|, |2\lambda + \omega_{\rm m}|)$, which yields a unified perturbation framework for a small modulation phase $\phi$ or a small modulation strength $\beta$. The first-order perturbed Floquet states are
\begin{align}
\ket{u_{+,k}}
    \approx
    \ket{+, k}_{\rm WS}
     & +\frac{\beta_{\rm cross}}{2\lambda-\omega_{\rm m}}\ket{-, k+1}_{\rm WS} \nonumber\\
     & -\frac{\beta_{\rm cross}}{2\lambda+\omega_{\rm m}}\ket{-, k-1}_{\rm WS}.
\label{eq:SmallPhiFloquetState}
\end{align}
The corresponding transition matrix elements are
\begin{align}
M_{\rm LR}^{(+,k)}
    &\approx
    \frac{1}{2}
    \left[J_k\left(\frac{2 \beta_{\rm in}}{\omega_{\rm m}}\right)+\beta_{\rm cross} Q_k\left(\frac{2 \beta_{\rm in}}{\omega_{\rm m}}\right)\right]^2, \label{eq:Small_Betacross_M}\\
    Q_k(x) &= \frac{J_{k+1}(x)}{2\lambda-\omega_{\rm m}}
    -\frac{J_{k-1}(x)}{2\lambda+\omega_{\rm m}}.
\end{align}
Note that in Eq.~\eqref{eq:Small_Betacross_M}, the only imaginary term is $\beta_{\rm cross}$, which determines the leading-order nonreciprocity. Substituting the matrix elements into Eq.~\eqref{eq:Resonance_EP_Condition} gives the leading-order expression for the exceptional points near the $\ell$-th order symmetry-protected crossing, i.e., $\omega_\mathrm{m} \approx  \lambda / \ell$:
\begin{align}
    \delta_{\mathrm{LR}}^{(\ell)}
    \approx
    \gamma\,
    \frac{\mathrm{Im}(\beta_{\rm cross})\,J_{-\ell}\left(\frac{2 \beta_{\rm in}}{\omega_{\rm m}}\right)Q_{-\ell}\left(\frac{2 \beta_{\rm in}}{\omega_{\rm m}}\right)}
    {J_{-\ell}^2\left(\frac{2 \beta_{\rm in}}{\omega_{\rm m}}\right)-|\beta_{\rm cross}|^2Q_{-\ell}^2\left(\frac{2 \beta_{\rm in}}{\omega_{\rm m}}\right)}.
\end{align}
Substituting $\beta_{\rm in} = \frac{\beta}{2}\cos\left(\frac{\phi}{2}\right)$ and $\beta_{\rm cross}= -i\frac{\beta}{2}\sin\left(\frac{\phi}{2}\right)$ provides useful limiting expressions for understanding the nonreciprocity in the small $\phi$ limit or the small $\beta$ limit. For example, we consider the first-order crossing, where $\ell = 1$. For small $\phi$ and general values of $\beta$, to leading order in $\phi$, the EPs are located at
\begin{align}
    \delta_{\mathrm{LR}}^{(1)} \approx -\gamma\frac{\beta\phi}{4\lambda}
    \left[
    \frac{3J_{0}\left(\frac{\beta}{\omega_{\rm m}}\right) - J_{-2}\left(\frac{\beta}{\omega_{\rm m}}\right)
    }
    {3 J_{-1}\left(\frac{\beta}{\omega_{\rm m}}\right)}
    \right].
\end{align}
For small $\beta$ and general values of $\phi$, except $\phi = \pi/2$ where $\mathrm{Re}(M_{\rm LR}^{(+, -\ell)})$ vanishes, the EPs are located, to leading order in $\beta$, at
\begin{align}
    \delta_{\mathrm{LR}}^{(1)} \approx \gamma\,
    \frac{\tan(\phi/2)}
    {1- \tan^2(\phi/2)} = \frac{\gamma}{2}\tan(\phi).
\end{align}
The above expression provides useful insight into the $\phi$-dependence of the nonreciprocity. For $\phi\to 0$ or $\phi\to \pi$, the two EPs $\lambda_{\rm RL} = 0$ and $\lambda_{\rm LR} = 0$ overlap, which corresponds to vanishing nonreciprocity. In contrast, for $\phi\to \pi/2$, the separation between the two EPs is maximized. This is consistent with our physical intuition that the system is symmetric for $\phi = 0$ or $\phi = \pi$ and maximally asymmetric for $\phi = \pi/2$.

\section{Nonreciprocity of Photon Number}
\label{sec:nonreciprocity_photon_number}
For a qubit system, the total excitation number is often more experimentally
relevant than linear transmission at $\omega_0$. In the weak-excitation
limit, the oscillator analogue is the photon number, obtained
by summing the squared coherent amplitudes over all sidebands.
In this section we derive the necessary conditions for an SPTM dimer to display non-negligible photon-number nonreciprocity.

At zero dissipation, parity-time symmetry enforces reciprocal total power transmission. Finite dissipation removes this constraint, but away from a symmetry-protected quasienergy crossing it produces only a perturbative directional correction to a finite reciprocal background. The total power transmission is obtained by summing intensities over all output frequencies; we further show that, for nonzero static coupling $\lambda$, these contributions cannot all vanish simultaneously. Appreciable photon-number nonreciprocity is therefore confined near the protected crossing, where the detuning becomes comparable to the loss rate and dissipation becomes
non-perturbative.

Using the same Floquet expansion as in Eq.~\eqref{eq:Floquet_Sideband_Expansion},
we express the coherent photon number averaged over one modulation period $T_{\rm m}=\frac{2\pi}{\omega_{\rm m}}$ as the sum of the squared sideband amplitudes over all sideband frequencies $\omega = \omega_{\rm p} - n\omega_{\rm m}$:
\begin{align}
\frac{1}{T_{\rm m}}\int_0^{T_{\rm m}}|a_{\rm L/R}(t)|^2dt
=\sum_{\omega} |a_{\rm L/R}(\omega)|^2.
\label{eq:time_average_total_photon_relation}
\end{align}
For input from site $j'$ to output site $j$, we define the total power transmission $\mathcal{T}_{j\leftarrow j'}$ as
\begin{align}
    \mathcal{T}_{j\leftarrow j'}
    =\sum_n
    \left|
    \bra{j,n}\hat{\mathcal{G}}\ket{j',0}
    \right|^2,
\end{align}
which connects the probe at site $j'$ to the total sideband response at site $j$. For a monochromatic input on the $R$ side, the total photon number on the $L$ side is
\begin{align}
    \sum_{\omega} |a_{\rm L}(\omega)|^2=|\varepsilon_{\mathrm{R}}|^2 \mathcal{T}_{\rm L\leftarrow R}.
\end{align}
Using this relation, we express the photon-number nonreciprocity used in the main text as
\begin{align}
\left(\sum_{\omega}|a(\omega)|^2\right)_{\rm asym}
=
\frac{\mathcal{T}_{\rm L\leftarrow R}-\mathcal{T}_{\rm R\leftarrow L}}
{\mathcal{T}_{\rm L\leftarrow R}+\mathcal{T}_{\rm R\leftarrow L}}.
\label{eq:Photon_Number_Non_Reciprocity}
\end{align}

As declared in Appendix~\ref{sec:Field_Nonreciprocity}, we restrict our analysis to $\Delta=0$. We first analyze the regime near the $\ell$-th order symmetry-protected crossing. Using the local detuning $\delta^{(\ell)}$ defined in Eq.~\eqref{eq:local_detuning}, we approximate the Green's function by the resonant contributions:
\begin{align}
    \hat{\mathcal{G}}
    \approx
    \frac{\ket{u_{+,-\ell}}\bra{u_{+,-\ell}}}{\delta^{(\ell)}-i\gamma/2}
    +
    \frac{\ket{u_{-,\ell}}\bra{u_{-,\ell}}}{-\delta^{(\ell)}-i\gamma/2}.
\end{align}
Using the parity-time symmetry, we obtain the nonreciprocal component of $\mathcal{T}$:
\begin{align}
\mathcal{T}_{\rm L\leftarrow R}-\mathcal{T}_{\rm R\leftarrow L}
&\approx
\frac{4\delta^{(\ell)}\gamma}
{((\delta^{(\ell)})^2+\gamma^2/4)^2}
\sum_n
\mathrm{Im}(A_{n, +}A_{n, -}^*),
\end{align}
where $A_{n, \pm}$ is a short-hand notation for
\begin{align}
    A_{n, \pm} =\braket{L,n|u_{\pm, \mp \ell}}\braket{u_{\pm, \mp \ell}|R,0}.
\end{align}
Photon-number nonreciprocity is therefore appreciable only when $|\delta^{(\ell)}|\sim\gamma$, within the linewidth-scale window around the symmetry-protected crossing.

Next, we show that away from any Floquet resonance, the normalized nonreciprocity defined in Eq.~\eqref{eq:Photon_Number_Non_Reciprocity} remains small. Under the non-resonant condition
\begin{align}
\gamma\ll\min_{\nu, k}|\tilde\epsilon_\nu+k\omega_{\rm m}|,
\end{align}
dissipation provides only a perturbative correction to $\hat{\mathcal{G}}$, leaving the Hamiltonian contribution dominant:
\begin{align}
    \hat{\mathcal{G}}
    =\left(\tilde{\mathcal H}-i\frac{\gamma}{2}\hat{\mathbb I}\right)^{-1}
    =\tilde{\mathcal H}^{-1}+\mathcal O(\gamma).
\end{align}
By the parity-time symmetry of $\tilde{\mathcal{H}}$, the Hamiltonian contribution is reciprocal:
\begin{align}
\bra{R,n}\tilde{\mathcal H}^{-1}\ket{L,0}
=
\left(
\bra{L,n}\tilde{\mathcal H}^{-1}\ket{R,0}
\right)^*.
\end{align}
Therefore, the total power transmission is dominated by a reciprocal background:
\begin{align}
\mathcal{T}_{\rm R\leftarrow L}=\mathcal{T}_{\rm L\leftarrow R}+\mathcal O(\gamma).
\end{align}
We will further show that this reciprocal background is strictly nonzero when $\lambda\neq0$ and $\gamma\to 0$. We define $\ket{\Phi}$ as
\begin{align}
    \ket{\Phi}=\tilde{\mathcal H}^{-1}\ket{R,0}
    =\ket{R}\otimes\ket{\Phi_{\mathrm{R}}}+\ket{L}\otimes\ket{\Phi_{\mathrm{L}}}.
    \label{eq:H_inv_action_local_site}
\end{align}
Here, $\ket{\Phi_{\mathrm{R}/\mathrm{L}}}$ are the $R/L$ site components of $\ket{\Phi}$, each a vector in the extended Floquet zone. The zero-loss total power transmission from $R$ to $L$ can be expressed in terms of $\ket{\Phi_{\mathrm{L}}}$ as
\begin{align}
    \left. \mathcal{T}_{\rm L\leftarrow R}\right|_{\gamma = 0}
    =\sum_n\left|\bra{L,n}\tilde{\mathcal H}^{-1}\ket{R,0}\right|^2
    =\|\ket{\Phi_{\mathrm{L}}}\|^2 .
\end{align}
We then show that $\ket{\Phi_{\mathrm{L}}}$ is strictly nonzero. We rewrite Eq.~\eqref{eq:H_inv_action_local_site} as $\tilde{\mathcal H}\ket{\Phi}=\ket{R,0}$, which can be decomposed into the $R$ and $L$ sectors:
\begin{align}
    \tilde{\mathcal H}_{\rm RR}\ket{\Phi_{\mathrm{R}}}+\lambda\ket{\Phi_{\mathrm{L}}}&=\ket{0},
    \\
    \lambda\ket{\Phi_{\mathrm{R}}}+\tilde{\mathcal H}_{\rm LL}\ket{\Phi_{\mathrm{L}}}&=0,
\end{align}
where $\ket{0}$ denotes $\ket{n=0}$, $\tilde{\mathcal H}_{\rm LL}$ and $\tilde{\mathcal H}_{\rm RR}$ are the $L$ and $R$ blocks of $\tilde{\mathcal H}$ acting on the extended Floquet zone. They are given by
\begin{align}
    \tilde{\mathcal H}_{\rm LL} &= \omega_\mathrm{m} \hat{n} + \frac{\beta}{2}(e^{-\frac{i\phi}{2}} \hat{T} + e^{\frac{i\phi}{2}} \hat{T}^\dagger), \\
    \tilde{\mathcal H}_{\rm RR} &= \omega_\mathrm{m} \hat{n} + \frac{\beta}{2}(e^{\frac{i\phi}{2}} \hat{T} + e^{-\frac{i\phi}{2}} \hat{T}^\dagger).
\end{align}
Eliminating $\ket{\Phi_{\mathrm{R}}}$ gives
\begin{align}
    \hat{W}\ket{\Phi_{\mathrm{L}}}=-\lambda\ket{0},
    \qquad
    \hat{W}=\tilde{\mathcal H}_{\rm RR}\tilde{\mathcal H}_{\rm LL}-\lambda^2\hat{\mathbb{I}}.
\end{align}
By the Cauchy--Schwarz inequality, we can directly obtain a lower bound on the squared norm of $\ket{\Phi_{\mathrm{L}}}$ as follows:
\begin{align}
    \|\ket{\Phi_{\mathrm{L}}}\|^2
    &\ge
    \frac{|\bra{0}\hat{W}\ket{\Phi_{\mathrm{L}}}|^2}{\|\hat{W}^\dagger\ket{0}\|^2} \\
    &=
    \frac{4\lambda^2}
    {\left(\beta^2\cos\phi-2\lambda^2\right)^2
    +2\beta^2\omega_{\rm m}^2+\beta^4/2} .
    \label{eq:PowerLowerBound}
\end{align}
Thus, an excitation injected into $R$ necessarily develops an $L$ component through the static coupling before being distributed among Floquet sidebands. The leading reciprocal component of $\mathcal{T}$ is therefore finite; hence, for $\gamma \ll \min_{\nu,k}|\tilde\epsilon_\nu+k\omega_{\rm m}|$, we have
\begin{align}
\frac{\mathcal{T}_{\rm L\leftarrow R}-\mathcal{T}_{\rm R\leftarrow L}}
{\mathcal{T}_{\rm L\leftarrow R}+\mathcal{T}_{\rm R\leftarrow L}}
= \mathcal{O}(\gamma).
\end{align}
This shows that appreciable nonreciprocity of total photon number is confined to the vicinity of symmetry-protected crossings because the reciprocal background cannot be canceled simultaneously in all sideband transmission channels.

\section{Floquet--Lindblad Steady State of the Lindbladian}\label{app:QubitFloquetLindblad} 
While the response of the oscillator system to a probe can be completely described by the coupled-mode equations and the Green's function introduced in Eq.~\eqref{eq:Greens_func}, describing the dynamics of qubit systems requires the full Lindblad master equation because of their strong anharmonicity.

For the qubit system under modulation and loss, the dynamics of the system state $\hat\rho$ are described by the Lindblad master equation:
\begin{align}
\frac{d}{dt}\hat{\rho}(t)=\mathcal{L}(t)\hat{\rho}(t),
\end{align}
where the time-periodic Liouvillian superoperator $\mathcal{L}(t)$ is given by
\begin{align}
\mathcal{L}(t)\hat{\rho} = -i[\hat{H}(t) + \hat{V}(t), \hat{\rho}] + \sum_{j = \mathrm{L}, \mathrm{R}} \gamma \mathcal{D}[\hat{\sigma}_{j, -}]\hat{\rho},
\end{align} 
where $\hat{H}(t)$ is the qubit Hamiltonian defined in Eq.~\eqref{time_dependent_Hamiltonian}, $\hat{V}(t) = \sum_{j = \mathrm{L}, \mathrm{R}} \varepsilon_{j}e^{-i\omega_0 t} \hat{\sigma}_{j, +} + h.c. $ is the probe term and $\gamma$ is the qubit loss rate. $\mathcal{D}[\hat{L}]\hat{\rho}
= \hat{L}\hat{\rho}\hat{L}^{\dagger}
- \frac{1}{2}\{\hat{L}^{\dagger}\hat{L},\hat{\rho}\}$
is the Lindblad dissipator.

To characterize the steady-state response of the driven-dissipative system, we compute the Floquet--Lindblad steady state $\hat{\rho}_{\mathrm{ss}}(t)$ \cite{Dai2016, Chinzei2020, Chen2024}, which evolves periodically with the modulation period $T_{\rm m}$ under the master equation,
\begin{align}
\hat{\rho}_{\mathrm{ss}}(t+T_{\rm m})=\hat{\rho}_{\mathrm{ss}}(t).
\end{align}
After a sufficiently long evolution, $\hat{\rho}(t)$ converges to $\hat{\rho}_{\rm ss}(t)$. The Floquet--Lindblad steady state is calculated numerically using the QuTiP package \cite{Lambert2026}.

For an observable $\hat{O}$, we concentrate solely on its expectation value over time in the Floquet--Lindblad steady state, $\frac{1}{T_{\mathrm{m}}}
\int_0^{T_{\mathrm{m}}}
\mathrm{Tr}
\left[
\hat{O}\hat{\rho}_{\mathrm{ss}}(t)
\right]
dt$.
In Appendix~\ref{app:extendedSims}, we use numerical methods to explore $P = \langle \hat{P} \rangle$, the time-averaged expectation value of the qubit excitation. Its oscillator analogue is the time-averaged photon number, which by Eq.~\eqref{eq:time_average_total_photon_relation} is equivalent to $\sum_\omega |a(\omega)|^2$.

\begin{figure*}
    \centering
    \includegraphics[width=\textwidth]{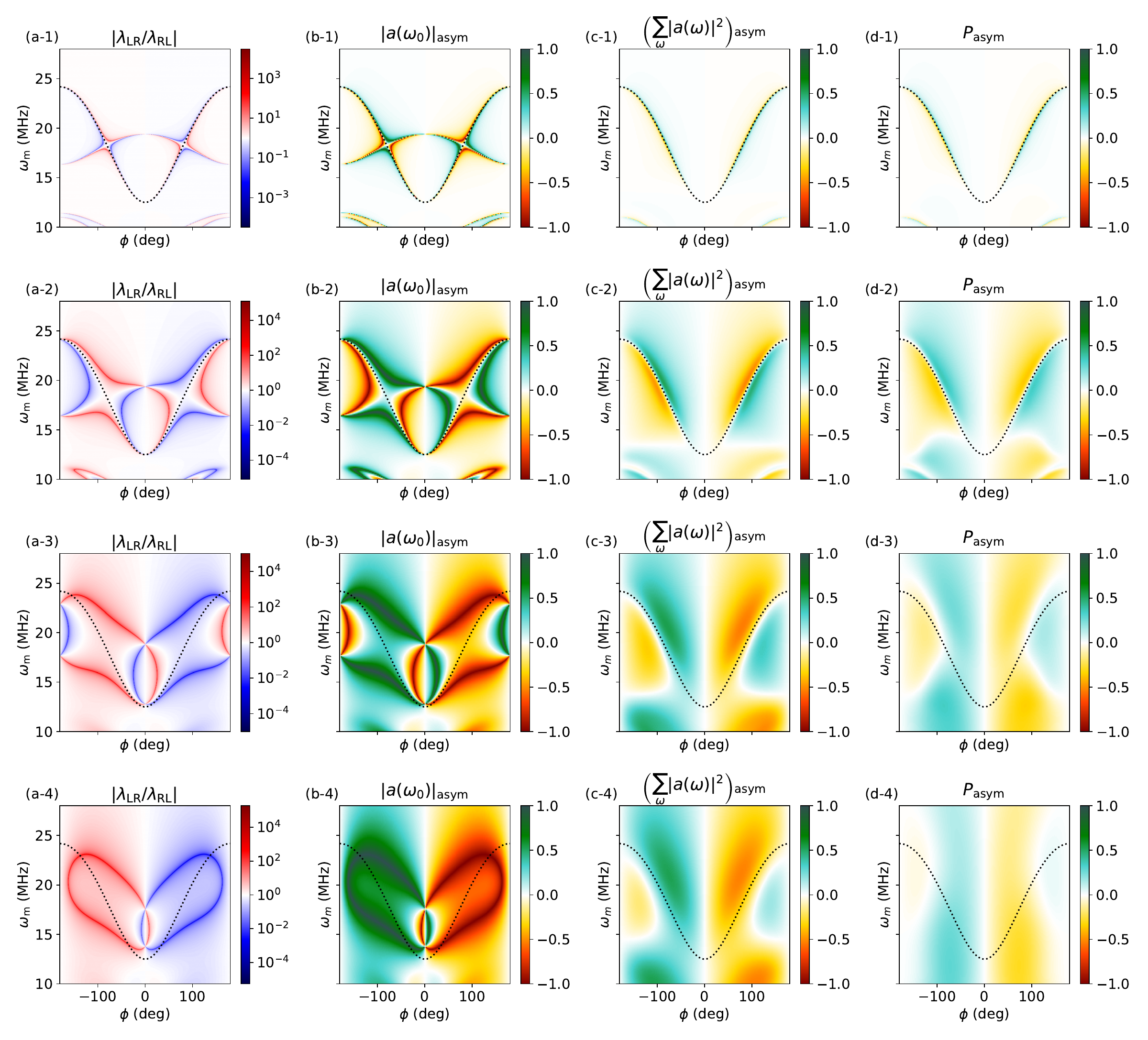}
    \caption{Nonreciprocity of various physical quantities of modulated harmonic oscillator and qubit systems. Column (a) Magnitude contrast between the effective couplings, $|\lambda_\text{LR}/\lambda_\text{RL}|$. Columns (b)--(d) Nonreciprocity of different physical observables. (b) Oscillator-field amplitude
    $|a(\omega_0)|$.
    (c) Total oscillator photon number
    $\sum_{\omega} |a(\omega)|^2$. (d) Qubit excited-state population $P$ in the Floquet--Lindblad steady state. Rows 1--4 correspond to dissipation rates of $\gamma = 0.1,\, 1.6,\, 6,\, 10 \, \rm{MHz}$, respectively. Columns (b)--(d) are simulated using probe strengths of $\varepsilon = 0.125, \, 2.0, \,7.5, \,12.5\, \rm MHz$ for rows 1--4, respectively, scaling linearly with $\gamma$ to maintain a similar level of excitation.}
    \label{fig:nonreciprocities}
\end{figure*}

\section{Extended Data of Nonreciprocity}\label{app:extendedSims}

Here we compare nonreciprocity exhibited by SPTM harmonic-oscillator and qubit dimers versus dissipation rate and probe strength.
Fig.~\ref{fig:nonreciprocities} shows the ratios between the nonreciprocal effective couplings $\lambda_{\rm RL}, \lambda_{\rm LR}$, as well as the asymmetric component
$O_{\mathrm{asym}}$ for different qubit and oscillator observables, using the same Hamiltonian
parameters as in Fig.~\ref{harmonic_oscillator}.
For different dissipation rates, we observe behavior similar to that shown in Fig.~\ref{observables}. 
For harmonic oscillators, the $\Delta= 0$ oscillator-field amplitude $|a(\omega_{0})|$ demonstrates maximal nonreciprocity at exceptional points (where $\lambda_{\rm LR} = 0$ or $\lambda_{\rm RL} = 0$). For small $\gamma$, one set is located near the symmetry-protected crossing, while the other set is near the non-resonant cancellation point. At larger $\gamma$, the exceptional points begin to deviate from the symmetry-protected crossing line, forming ring-like structures that shrink as $\gamma$ increases. For the total oscillator photon number, the maximal nonreciprocity at small $\gamma$ occurs only near the symmetry-protected crossing. This aligns with our proof in Appendix~\ref{sec:nonreciprocity_photon_number} that the nonreciprocity of the total oscillator photon number vanishes as $\gamma \to 0$ away from the symmetry-protected crossing. The nonreciprocity of the qubit population $P$ shows features similar to those of the oscillator photon number, though with reduced contrast due to excitation saturation.

\begin{figure*}
    \centering
    \includegraphics[width=\textwidth]{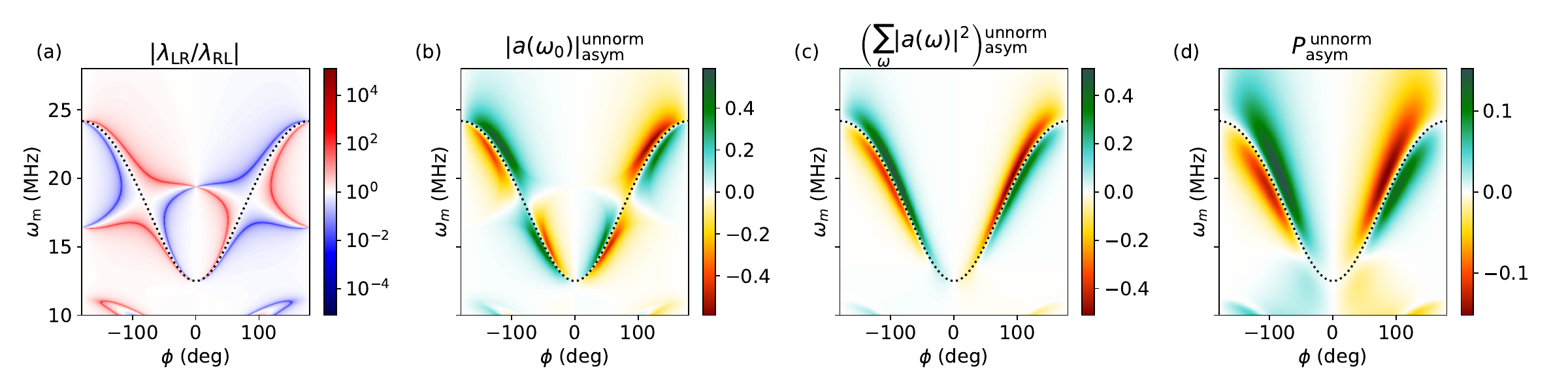}
    \caption{Magnitude contrast between the effective couplings and unnormalized nonreciprocity $O_{\rm asym}^{\rm unnorm}$ of various physical quantities of modulated harmonic oscillator and qubit systems. (a) Magnitude contrast between the effective couplings, $|\lambda_\text{LR}/\lambda_\text{RL}|$.  (b) Oscillator-field amplitude $|a(\omega_0)|$. (c) Total oscillator photon number $\sum_{\omega} |a(\omega)|^2$. (d) Qubit excited-state population $P$.}
    \label{fig:nonreciprocities_unormalized}
\end{figure*}

\begin{figure*}
    \centering
    \includegraphics[width=\textwidth]{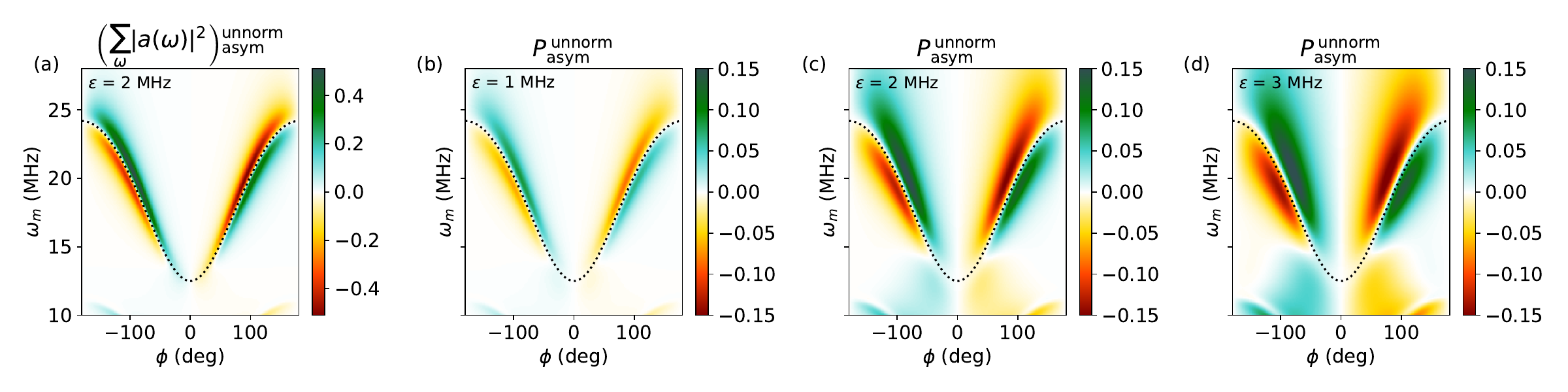}
    \caption{Unnormalized nonreciprocity $O_{\rm asym}^{\rm unnorm}$ of oscillator photon number and qubit population under different probe strengths. Panel (a) shows the nonreciprocity of the oscillator photon number, while panels (b)--(d) show the nonreciprocity of the qubit population under different probe strengths $\varepsilon$. The dissipation rate is set to $\gamma = 1.6\, \rm MHz$.}
    \label{fig:nonreciprocities_drive_strength}
\end{figure*}

To show that the non-resonant cancellation point does not contribute significant nonreciprocal transmission, we evaluate the unnormalized asymmetric component as
\begin{align}
    O_{\rm asym}^{\rm unnorm} = O_{\mathrm{LR}} - O_\mathrm{RL}.
\end{align}
Without the normalization, this measure only highlights configurations in which the transmission is \emph{both} large and significantly nonreciprocal, and thus removes features at the non-resonant branch of EPs.
Fig.~\ref{fig:nonreciprocities_unormalized} demonstrates the unnormalized nonreciprocity for oscillator and qubit observables. For all three observables---the oscillator-field amplitude at $\omega_{0}$, the total photon number, and the qubit excited-state population---the unnormalized nonreciprocity reaches its maximum only near the symmetry-protected crossing.

To distinguish the difference between oscillator photon number and qubit excitation, we plot the unnormalized nonreciprocity of the oscillator photon number and the qubit population for $\gamma = 1.6$~MHz, varying the probe strength $\varepsilon_{\mathrm{R}}$ for the qubits in Fig.~\ref{fig:nonreciprocities_drive_strength}. We observe that, under strong drive, the nonreciprocity of the qubit population saturates, while the region of nonreciprocity broadens. This is due to the saturation of the qubit population under strong drive, which reduces the contrast of nonreciprocity.

\section{Device Fabrication and Characterization}
\label{sec:device_characterization}

\begin{figure}
\centering
    \includegraphics[width=1\columnwidth]{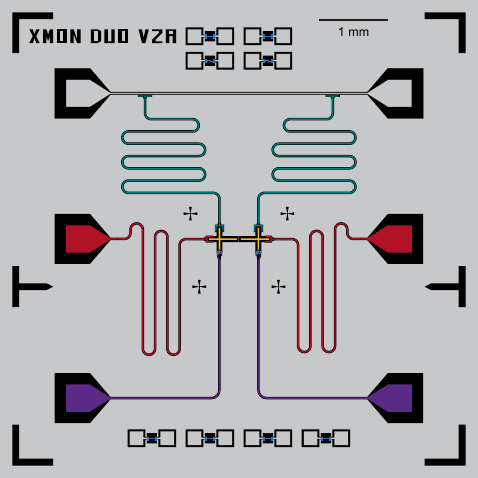}
    \vspace{-0.2cm}
    \caption{Computer-aided design of the superconducting-circuit device.
    The device consists of two capacitively coupled frequency-tunable transmon qubits (yellow). Independent microwave drive lines (red) provide qubit control, flux bias lines (purple) enable dc flux tuning and temporal modulation, and half-wavelength coplanar waveguide resonators (green) are used for dispersive readout. The scale bar corresponds to 1~mm.
    }
    \label{device_CAD}
\end{figure}

The device is fabricated on a $7\times7$ $\text{mm}^2$ sapphire substrate with a tantalum (Ta) superconducting top layer. Feedlines, qubit drive lines, flux bias lines, and readout resonators are patterned using standard photolithography followed by wet etching (CAD layout shown in Fig.~\ref{device_CAD}), while the SQUIDs are fabricated by electron-beam lithography and shadow evaporation of aluminum. Each frequency-tunable transmon consists of two Manhattan-style Josephson junctions that are designed to have $E_{\rm J}/h$ of $10.31$~GHz and $19.31$~GHz, respectively, giving a total frequency-tuning range of $3.76-7$~GHz.
The basic device parameters are summarized in Table~\ref{table_device_parameters}.

\begin{table}[!htbp]
\caption{\textbf{Device characterization}}
\centering
\begin{tabular}{lcc}
\hline \\[-2.5ex]
Parameter & $Q_{\rm L}$ & $Q_{\rm R}$ \\
\hline \\[-2ex]
Qubit frequency range $\omega_{\text{q}}$ (GHz) & 3.76--7 & 3.76--7 \\
Anharmonicity $\alpha$ (MHz) & -220 & -220 \\
$T_1$~$(\mu \rm s)$  & 13.4 & 21.0 \\
$T_2$~$(\rm ns)$ & $<200$ & $<200$ \\
$T_{2,\mathrm{echo}}$~$(\mu \rm s)$ & 2.9 & 3.4 \\
Readout frequency $\omega_{\text{r}}$ (GHz) & 6.326 & 6.546 \\
Readout linewidth $\kappa$ (kHz) & 320 & 550 \\
\hline
Qubit--qubit coupling $\lambda$ (MHz)
    & \multicolumn{2}{c}{12.4} \\
\hline
\end{tabular}
\label{table_device_parameters}
\end{table}

\section{Measurement Setup}
\label{sec:measurement_setup}

\begin{figure}
\centering
    \includegraphics[width=0.85\columnwidth]{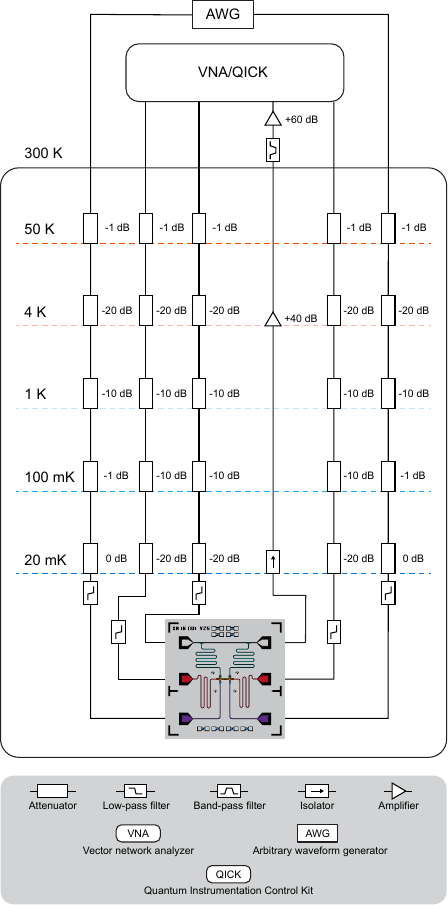}
    \caption{Experimental setup.
    Schematic of the wiring within the dilution refrigerator and the measurement equipment at room temperature. Two microwave drive lines, two flux bias lines, and a shared readout input and output line are connected to the device. The attenuation, filtering, and amplification at different temperature stages are indicated in the diagram.
    }
    \label{fig:fridge_wiring}
\end{figure}

The experimental setup used throughout the measurements in the main manuscript is depicted in Fig.~\ref{fig:fridge_wiring}. The device is mounted on the base plate of an Oxford Instruments Triton dilution refrigerator and cooled down to $20$~mK. Each qubit is connected to an individual microwave drive line and a flux bias line, while the two readout resonators share a common microwave input and output line. We perform basic device characterization using a vector network analyzer (VNA), while all measurements presented in the main manuscript are carried out using a Quantum Instrumentation Control Kit (QICK)~\cite{stefanazzi2022qick}, consisting of a Xilinx ZCU216 RFSoC board and an RF216 add-on board. The two qubit frequencies are controlled through the flux bias lines using a dual-channel Keysight 33622A function/arbitrary waveform generator (AWG), which supplies both the dc flux bias and ac modulation signals. The modulation frequency and amplitude are controlled by the AWG, while the differential modulation phase $\phi$ is adjusted by setting the relative phase between its two output channels.

\section{Modulation Parameter Calibration}
\label{sec:modulation_calibration}

\subsection{Modulation Strength Calibration}

To estimate the modulation strength applied to each qubit, we characterize the ratio between $\beta$ and the ac voltage applied by the AWG. This ratio cannot be inferred directly from the dc flux dependence of the qubit frequency, since the flux bias lines have different attenuation for dc and ac signals. In addition, the frequency-dependent crosstalk between the two lines needs to be characterized and compensated.

\begin{figure*}
    \centering
    \includegraphics[width=\textwidth]{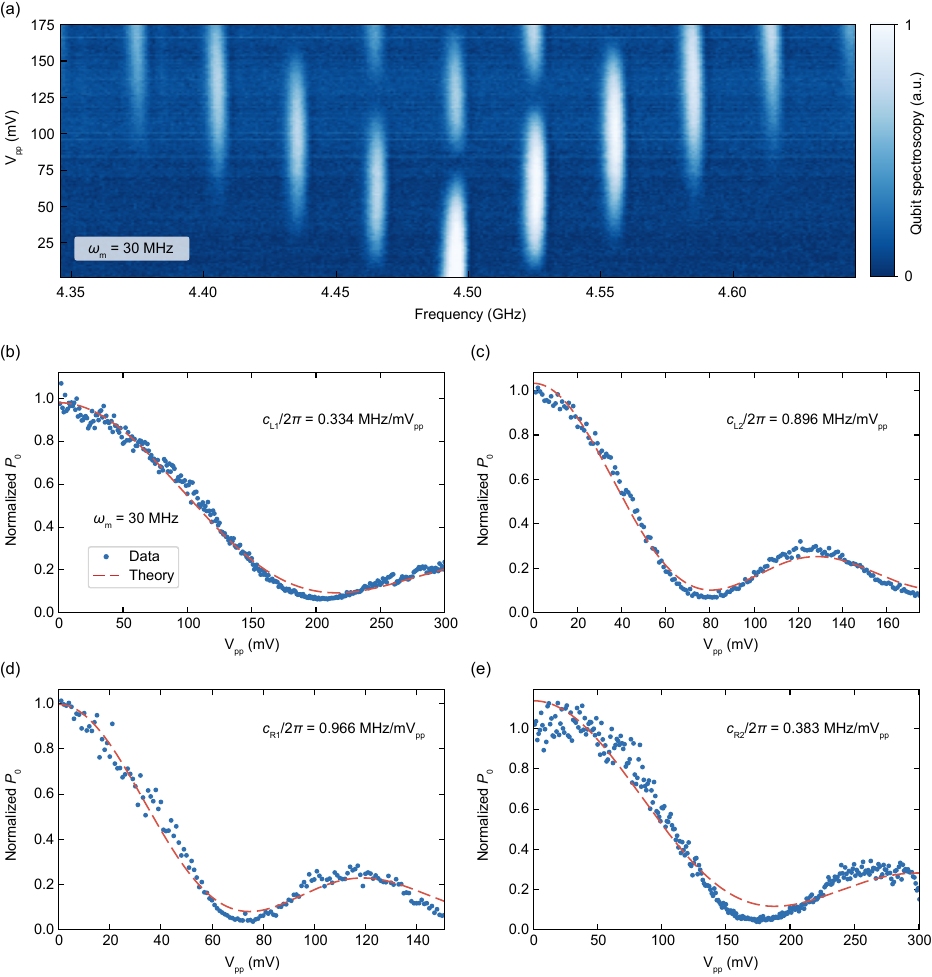}
    \caption{Modulation strength calibration.
    (a) Qubit spectroscopy of $Q_{\rm L}$ as a function of the applied ac voltage amplitude $V_{\mathrm{pp}}$ through flux bias line 2. The modulation generates sidebands separated by $\omega_{\rm m}=30$~MHz, with spectral weights that vary with the applied voltage.
    (b)--(e) Normalized central spectroscopy peak magnitude $P_0$ as a function of $V_{\mathrm{pp}}$ for the four combinations of qubits and flux bias lines: (b) $Q_{\rm L}$, line 1; (c) $Q_{\rm L}$, line 2; (d) $Q_{\rm R}$, line 1; and (e) $Q_{\rm R}$, line 2. Blue points show the experimental data, while red dashed lines are fits to the Bessel-function model in Eq.~\eqref{eq:beta_calibration}. The extracted coefficients $c_{jk}$ provide the calibrated voltage-to-modulation conversion ratios.
    }
    \label{fig:beta_calibration}
\end{figure*}

We first detune the two qubits and bring the qubit of interest close to the operating frequency of $4.5$~GHz. A sinusoidal modulation at $\omega_{\rm m}=30$~MHz is applied through one flux bias line, while qubit spectroscopy is measured as a function of the applied voltage amplitude $V_{\mathrm{pp}}$. Fig.~\ref{fig:beta_calibration}(a) shows an example of the measured spectroscopy for $Q_{\rm L}$ under modulation through flux bias line 2. As the applied voltage increases, the central spectroscopy peak is suppressed while additional sidebands emerge and evolve in strength.
Sinusoidal frequency modulation on a single qubit corresponds to generation of a single WS ladder, producing eigenstates (sidebands) separated by $\omega_{\rm m}$, with amplitude $\psi_n = J_{n} \left(\frac{\beta}{\omega_\text{m}} \right)$ for each sideband, where $J_n$ is the $n$th-order Bessel function of the first kind
~\cite{Li2013MotionalAveraging,WS_solution}.
In the weak-excitation limit, 
the central spectroscopy peak magnitude $P_0$ can be approximated by $|\psi_0|^2$: 
\begin{equation}
    P_0(V_{\mathrm{pp}})
    \approx A\left|J_0\left(
    \frac{cV_{\mathrm{pp}}}{\omega_{\rm m}}
    \right)\right|^2+B,
    \label{eq:beta_calibration}
\end{equation}
where $c=\beta/V_{\mathrm{pp}}$ is the estimated voltage-to-modulation conversion ratio, and $A$ and $B$ are phenomenological parameters accounting for the signal scale and background, respectively. Figs.~\ref{fig:beta_calibration}(b)--(e) show the measured central peak magnitude and the corresponding fits for the four combinations of qubits and flux bias lines.

Repeating this procedure for both flux bias lines acting on each qubit, we denote the resulting fitted conversion ratios by $c_{jk}$, where $j\in\{\mathrm{L},\mathrm{R}\}$ labels the qubit and $k\in\{1,2\}$ labels the flux bias line. Near the operating frequency, we find
\begin{equation}
    \frac{1}{2\pi}
    \begin{pmatrix}
        c_{\mathrm{L}1} & c_{\mathrm{L}2}\\
        c_{\mathrm{R}1} & c_{\mathrm{R}2}
    \end{pmatrix}
    \approx
    \begin{pmatrix}
        0.33 & 0.90\\
        0.97 & 0.38
    \end{pmatrix}
    \ \mathrm{MHz}/\mathrm{mV}_{\mathrm{pp}}.
\end{equation}
These coefficients provide a conversion between the applied ac voltages and the modulation strengths used in the experiment.

\subsection{Modulation Phase Calibration}

In addition to the modulation strength, the relative modulation phase between the two qubits needs to be calibrated. The phase experienced by each qubit generally differs from the phase programmed on the AWG due to propagation delays and the frequency-dependent responses of the flux bias lines. Furthermore, because each flux bias line couples to both qubits due to crosstalk, the modulation at each qubit is a superposition of contributions from the two AWG channels. To account for these effects, we express the complex modulation amplitudes at the qubits in terms of the applied voltages as
\begin{equation}
    \begin{pmatrix}
        \widetilde{\beta}_{\mathrm{L}}\\
        \widetilde{\beta}_{\mathrm{R}}
    \end{pmatrix}
    =
    \begin{pmatrix}
        c_{\mathrm{L}1}e^{i\theta_{\mathrm{L}1}} &
        c_{\mathrm{L}2}e^{i\theta_{\mathrm{L}2}}\\
        c_{\mathrm{R}1}e^{i\theta_{\mathrm{R}1}} &
        c_{\mathrm{R}2}e^{i\theta_{\mathrm{R}2}}
    \end{pmatrix}
    \begin{pmatrix}
        \widetilde{V}_1\\
        \widetilde{V}_2
    \end{pmatrix},
    \label{eq:complex_modulation_matrix}
\end{equation}
where $\widetilde{V}_k=V_{\mathrm{pp},k}e^{i\varphi_k}$ describes the voltage amplitude and programmed phase of AWG channel $k$, and $\widetilde{\beta}_j=\beta_j e^{i\phi_j}$ describes the resulting frequency-modulation amplitude and phase at qubit $j$. The coefficients $c_{jk}$ are the voltage-to-modulation conversion ratios obtained from the strength calibration, while $\theta_{jk}$ represent the additional phases accumulated along the modulation path from AWG channel $k$ to qubit $j$. Thus, the contribution from each channel has a phase $\varphi_k+\theta_{jk}$ at the corresponding qubit.

To measure the relative phase difference of the two contributions at a given qubit, we apply modulation through both flux bias lines at the same frequency. The voltage amplitudes are chosen using the strength calibration so that each line separately produces approximately the same modulation index, $\beta/\omega_{\rm m}\approx1.2$. We then sweep the programmed phase of one AWG channel while holding the other fixed and measure the qubit spectroscopy. When the two contributions interfere constructively, their modulation indices add to approximately $2.4$, close to the first zero of $J_0$, suppressing the central peak. When they interfere destructively, the effective modulation is minimized and the first-order sidebands are suppressed.

\begin{figure*}
    \centering
    \includegraphics[width=\textwidth]{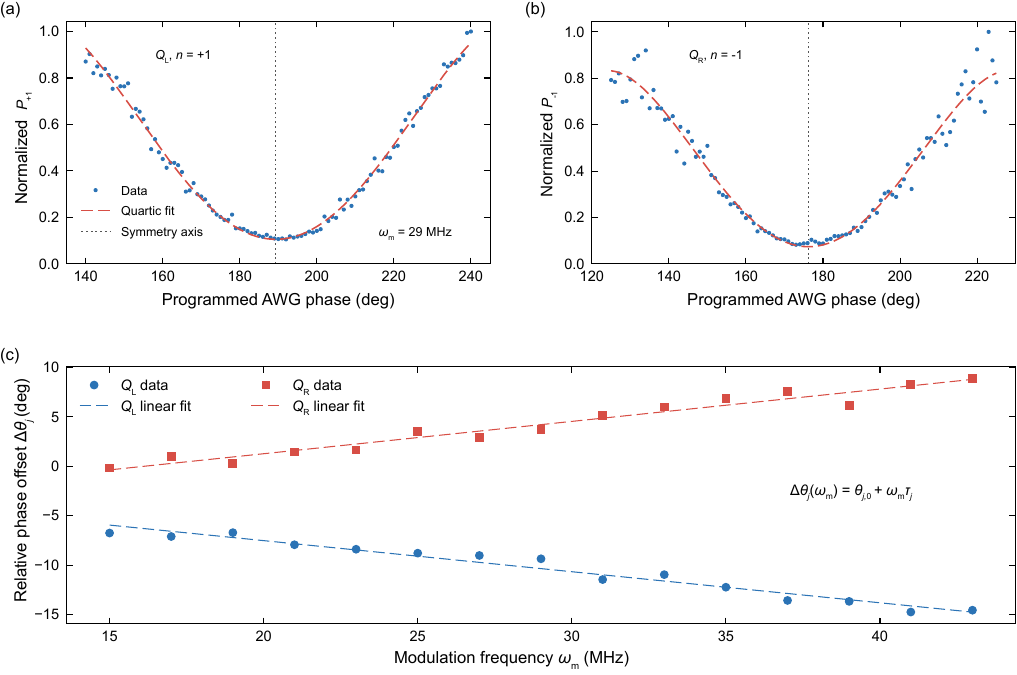}
    \caption{
    Modulation phase calibration.
    (a,b) Normalized first-order sideband peak magnitudes as functions of the programmed AWG phase for (a) $Q_{\rm L}$ ($n=+1$) and (b) $Q_{\rm R}$ ($n=-1$), measured at $\omega_{\rm m}=29$~MHz. Blue points show the experimental data, red dashed curves are symmetric fourth-order polynomial fits, and vertical dotted lines indicate the estimated cancellation phases. Ideally, the two modulation contributions cancel at a programmed phase difference of $180^\circ$. Deviations of the measured cancellation phases from $180^\circ$ indicate the relative phase offsets between the two modulation paths.
    (c) Relative phase offsets $\Delta\theta_{\rm L}$ (blue circles) and $\Delta\theta_{\rm R}$ (red squares) extracted from the cancellation phases as functions of modulation frequency. Dashed lines are linear fits to Eq.~\eqref{eq:modulation_phase_delay}, used to determine the constant phase offsets and effective differential delays.
    }
    \label{fig:phi_calibration}
\end{figure*}

Fig.~\ref{fig:phi_calibration}(a,b) shows representative measurements at $\omega_{\rm m}=29$~MHz for the $n=+1$ sideband of $Q_{\rm L}$ and the $n=-1$ sideband of $Q_{\rm R}$, respectively. A symmetric fourth-order polynomial is used to estimate the symmetry axis of each dependence. For $Q_{\rm L}$, we sweep the phase of channel 1 while holding channel 2 fixed, while for $Q_{\rm R}$, we sweep channel 2 while holding channel 1 fixed. Ideally, the two modulation contributions should cancel when the programmed phases differ by $180^\circ$. However, the additional phase shifts accumulated along the two modulation paths cause the cancellation to occur at a different programmed phase. The deviation of the extracted cancellation phase from $180^\circ$ therefore provides an estimate of the relative phase shift between the two paths. Specifically, if the cancellation occurs at programmed phase differences $\varphi_{\mathrm{L}}^{\rm cancel}$ and $\varphi_{\mathrm{R}}^{\rm cancel}$, we define
\begin{equation}
    \begin{aligned}
        \Delta\theta_{\mathrm{L}}
        &=\theta_{\mathrm{L}1}-\theta_{\mathrm{L}2}
        = 180^\circ-\varphi_{\mathrm{L}}^{\rm cancel},\\
        \Delta\theta_{\mathrm{R}}
        &=\theta_{\mathrm{R}2}-\theta_{\mathrm{R}1}
        = 180^\circ-\varphi_{\mathrm{R}}^{\rm cancel}.
    \end{aligned}
\end{equation}

We repeat this measurement for modulation frequencies from $15$ to $43$~MHz. The frequency dependence of the relative phase shifts is approximated by
\begin{equation}
    \Delta\theta_j(\omega_{\rm m})
    =\theta_{j,0}+\omega_{\rm m}\tau_j,
    \label{eq:modulation_phase_delay}
\end{equation}
where $\theta_{j,0}$ is a frequency-independent phase offset and $\tau_j$ represents an effective differential propagation delay. As shown in Fig.~\ref{fig:phi_calibration}(c), linear fits give $\theta_{\mathrm{L},0}\approx-1.229^\circ$ and $\tau_{\mathrm{L}}\approx-0.875$~ns for $Q_{\rm L}$, and $\theta_{\mathrm{R},0}\approx-5.274^\circ$ and $\tau_{\mathrm{R}}\approx0.910$~ns for $Q_{\rm R}$. These values provide corrections for the frequency-dependent phase differences between the modulation paths.

Together with the strength calibration, the phase measurements provide the information needed to find the AWG voltages and phases required to produce a desired modulation setting at the two qubits. Returning to Eq.~\eqref{eq:complex_modulation_matrix}, the four phase offsets $\theta_{jk}$ describe the four modulation paths from the two AWG channels to the two qubits. However, since only the relative modulation phase $\phi=\phi_{\mathrm{R}}-\phi_{\mathrm{L}}$ matters for our experiment, three independent phase differences are sufficient to characterize these paths. The individual-qubit measurements determine two of them, $\Delta\theta_{\mathrm{L}}$ and $\Delta\theta_{\mathrm{R}}$, leaving the phase difference $\theta_{\mathrm{R}1}-\theta_{\mathrm{L}2}$ undetermined.

To see how this remaining offset affects the AWG settings, consider a desired modulation strength $\beta$ and a differential phase $\phi$ at both qubits. In principle, the required complex AWG voltages can be obtained by inverting the modulation matrix $M$ in Eq.~\eqref{eq:complex_modulation_matrix}. By factoring out the reference phase of each qubit, we can express this inversion in terms of the measured phase differences:
\begin{equation}
    \begin{aligned}
    \begin{pmatrix}
        \widetilde{V}_1\\
        \widetilde{V}_2
    \end{pmatrix}
    &=
    \begin{pmatrix}
        c_{\mathrm{L}1}e^{i\theta_{\mathrm{L}1}} &
        c_{\mathrm{L}2}e^{i\theta_{\mathrm{L}2}}\\
        c_{\mathrm{R}1}e^{i\theta_{\mathrm{R}1}} &
        c_{\mathrm{R}2}e^{i\theta_{\mathrm{R}2}}
    \end{pmatrix}^{-1}
    \begin{pmatrix}
        \beta e^{-i\phi/2}\\
        \beta e^{i\phi/2}
    \end{pmatrix}\\
    &=
    \overline{M}^{-1}
    \begin{pmatrix}
        e^{i\theta_{\mathrm{L}2}} & 0\\
        0 & e^{i\theta_{\mathrm{R}1}}
    \end{pmatrix}^{-1}
    \begin{pmatrix}
        \beta e^{-i\phi/2}\\
        \beta e^{i\phi/2}
    \end{pmatrix},
    \end{aligned}
    \label{eq:modulation_voltage_calculation}
\end{equation}
where
\begin{equation}
    \overline{M}=
    \begin{pmatrix}
        c_{\mathrm{L}1}e^{i\Delta\theta_{\mathrm{L}}} &
        c_{\mathrm{L}2}\\
        c_{\mathrm{R}1} &
        c_{\mathrm{R}2}e^{i\Delta\theta_{\mathrm{R}}}
    \end{pmatrix}.
\end{equation}
Therefore, Eq.~\eqref{eq:modulation_voltage_calculation} can be written as
\begin{equation}
\begin{pmatrix}
        \widetilde{V}_1\\
        \widetilde{V}_2
    \end{pmatrix}
    =
    e^{-i(\theta_{\mathrm{L}2}+\theta_{\mathrm{R}1})/2}
    \overline{M}^{-1}
    \begin{pmatrix}
        \beta e^{-i\phi'/2}\\
        \beta e^{i\phi'/2}
    \end{pmatrix},
    \label{eq:final_conversion_matrix}
\end{equation}
which contains only the measured phase differences, and a shifted differential modulation phase
\begin{equation}
    \phi'=\phi+\theta_{\mathrm{L}2}-\theta_{\mathrm{R}1}.
    \label{eq:remaining_modulation_phase}
\end{equation}
The phase factor $e^{-i(\theta_{\mathrm{L}2}+\theta_{\mathrm{R}1})/2}$ in Eq.~\eqref{eq:final_conversion_matrix} is a global phase and can therefore be omitted. The additional phase offset $\theta_{\mathrm{L}2}-\theta_{\mathrm{R}1}$ in Eq.~\eqref{eq:remaining_modulation_phase} can be determined from the symmetry axis of the coupled-qubit measurements in Fig.~\ref{fm_and_phi_scan}, which is centered at zero, indicating that this offset is negligible. We therefore take $\phi=\phi'$ in the subsequent measurements and use $\overline{M}$ to calculate the AWG voltages and phases.

\vspace{15pt}

\bibliographystyle{apsrev4-2}
\bibliography{main_refs}

\end{document}